\documentclass[11pt]{article}

\usepackage[a4paper,margin=2.5cm]{geometry}

\usepackage{amsmath,amssymb,amsfonts}
\usepackage{graphicx}
\usepackage{multirow}
\usepackage{booktabs}
\usepackage[title]{appendix}
\usepackage{algorithm}
\usepackage{algorithmicx}
\usepackage{algpseudocode}
\usepackage[authoryear,round]{natbib}
\usepackage{hyperref}
\usepackage{parskip}
\usepackage{xcolor}

\begin{document}
	\title{Option Pricing and Market Calibration of Merton--Garman Stochastic Volatility via Feynman Path Integrals and Neural Surrogates
}
	\author{ Cl\'audia Nunes\footnote{Email: \tt cnunes@math.tecnico.ulisboa.pt}   \\ {\small CEMAT and Instituto Superior T\'{e}cnico\footnote{Department of Mathematics and CEMAT, Av. Rovisco Pais, 1049-001, Lisboa, Portugal}}
\and
Pedro Teig\~ao\footnote{Email: \tt pedro.teigao@tecnico.ulisboa.pt }   \\ {\small CEMAT and Instituto Superior T\'{e}cnico\footnote{Department of Mathematics and CEMAT, Av. Rovisco Pais, 1049-001, Lisboa, Portugal}}
}

\date{%
November 2026 \\
\vspace{-5mm}
}

\maketitle
\begin{abstract}
\noindent
\normalsize
\noindent

We develop a hybrid path-integral and neural-surrogate framework for option pricing and market calibration under the Merton--Garman stochastic volatility model. Building on a Hamiltonian formulation and Feynman path integrals, we derive a semi-analytical pricing method that analytically integrates over the asset-price path, reducing the original path integral to a lower-dimensional numerical problem involving only the stochastic volatility process. We benchmark this approach against standard Monte Carlo simulation and show that, for comparable statistical accuracy, it delivers a 3.7- to 15-fold speedup while reducing memory usage by approximately 50\%, with the largest gains for deep out-of-the-money options and long maturities. A systematic sensitivity analysis further reveals how the model parameters shape the implied volatility surface. To accelerate market calibration, we train neural-network surrogates that emulate the pricing operator, replacing computationally expensive forward evaluations with a single network inference while providing closed-form Greeks through automatic differentiation. Applying this framework to sixteen trading days of S\&P~500 index option data, we compare four calibration objectives reflecting the priorities of market makers, risk managers, structurers, and exotics desks. We show that the choice of calibration objective materially influences which regions of the implied volatility surface are fitted most accurately. Together, these results demonstrate that combining semi-analytical path-integral pricing with neural surrogates provides a scalable framework for fast option valuation, real-time market calibration, and application-aware fitting of stochastic volatility models.

\bigskip


\end{abstract}

\section{Introduction}\label{sec1}

The Black--Scholes model prices European options by modelling the asset price as geometric Brownian motion~\citep{black1973pricing},
\begin{align}
dS(t) = \phi S(t)\,dt + \sigma S(t)\,dR(t),
\label{eq:sde}
\end{align}
where $\{S(t), t \geq 0\}$ is the underlying stock price, with $\phi$ representing the drift, $\sigma$ the volatility, and the process $\{R(t), t \geq 0\}$ being a Brownian motion. According to this model, the volatility is constant. 

Invoking a no-arbitrage self-financing portfolio argument, standard in mathematical finance~\citep{wilmott1995mathfin} and revisited from a statistical-physics perspective~\citep{ziemann2021physicsfinance}, it is possible to prove that the price $\Pi$ of a path-independent option with terminal payoff function $G(T,S(T))$, where $T$ is the maturity, is the solution of the partial differential equation
\begin{align}
\frac{\partial \Pi}{\partial t} + rS\frac{\partial \Pi}{\partial S} + \frac{1}{2}\sigma^2 S^2\frac{\partial^2 \Pi}{\partial S^2} = r\Pi,
\label{eq:bs}
\end{align}
with terminal condition $\Pi(T,S)=G(T,S)$. Note that the drift $\phi$ of Eq.~\eqref{eq:sde} drops out entirely: derivative prices depend only on the risk-neutral measure, not on investor expectations. 

Despite its analytical tractability, the Black--Scholes model fails to reproduce the implied volatility surface $\sigma_{\mathrm{impl}}(K,T)$ observed in markets~\citep{jackwerth_rubinstein1996_recovering}, nor does it capture the fat-tailed return distributions documented empirically~\citep{bouchaud_potters2000_theory_of_financial_risks}. To address these limitations, stochastic volatility models replace the constant $\sigma$ with a variance process $\{V(t),t\geq 0\}$. Following Hull--White and Heston, we adopt the following (under the risk-neutral measure) model~\citep{hull1987pricing,heston1993closed}
\begin{align}
dS(t) &= r\,S(t)\,dt+\sqrt{V(t)}\,S(t)\,dR_1^Q(t), \nonumber\\
dV(t) &= (\lambda+\mu V(t))\,dt+\xi V(t)^{\alpha}\,dR_2^Q(t), \quad V(0)=\sigma_0^2,
\label{sisdiffeq}
\end{align}
where $\{R_1^Q(t),R_2^Q(t), t \geq 0\}$ are correlated Brownian processes, with constant correlation $\rho$. The affine-drift, power-law diffusion specification of $\{V(t), t \geq 0\}$ follows the general single-factor form introduced by Chan, Karolyi, Longstaff and Sanders (CKLS) for the short-term interest rate~\citep{chan1992empirical}, here applied instead to the variance process. Depending on the value of $\alpha$, this specification nests Vasicek-type ($\alpha=0$), CIR-type ($\alpha=\tfrac12$) and Dothan-type ($\alpha=1$) dynamics as special cases. We restrict throughout to $\alpha\in[\tfrac12,1]$, the range over which the CKLS-type diffusion remains well posed and admits the required finite moments~\citep{yamada1971uniqueness,andersen2007moment}. 

When $\lambda$ and $\mu$ are treated as free parameters---as in the training-data generation and market calibration described later in this work---we impose $\mu<0$ and $\lambda>0$ to ensure mean reversion toward the positive equilibrium
\begin{align}
V^*=-\frac{\lambda}{\mu}>0.
\end{align}
Indeed, the equilibrium is obtained by setting the deterministic drift $f(V)=\lambda+\mu V$ to zero, yielding $V^*=-\lambda/\mu$, which is positive since $\lambda$ and $\mu$ have opposite signs. Moreover, stability follows from $f'(V^*)=\mu<0$: for $V>V^*$, the drift is negative, whereas for $V<V^*$, it is positive, so the process is always pulled back toward $V^*$. This is the same restoring mechanism underlying the Hull--White and Heston variance processes adopted here~\citep{hull1987pricing,heston1993closed}, with mean-reversion speed $\kappa=-\mu>0$ and long-run level $\theta=\lambda/\kappa=V^*$. The non-mean-reverting limit $\lambda=\mu=0$, for which the drift vanishes identically, is a degenerate member of the same family. We use this case deliberately as a simplifying baseline in parts of this work (e.g.\ Section~\ref{sec:perf}), where the stability and Feller-type arguments below are not applicable. Finally, in the special case $\alpha=\tfrac12$, for which $V(t)$ follows a Cox--Ingersoll--Ross (CIR) diffusion~\citep{cox1985theory}, positivity of $V(t)$ additionally requires the Feller condition
\begin{align}
2\kappa\theta \ge \xi^2,
\end{align}
which, under our parametrization, reduces to
\begin{align}
2\kappa\theta =2(-\mu)\left(-\frac{\lambda}{\mu}\right) =2\lambda \;\;\Longrightarrow\;\; 2\lambda\ge\xi^2.
\label{eq:feller}
\end{align}
The boundary-truncation and heavy-tail effects documented numerically in Section~\ref{sec:perf} arise precisely in this degenerate, non-mean-reverting regime. With no drift to protect the boundary, the diffusion coefficient $\xi V^\alpha$ shrinks more slowly as $V\to0$ for smaller values of $\alpha$ (since, for $V<1$, $V^\alpha\to0$ more slowly as $\alpha$ decreases). Consequently, probability mass accumulates near the boundary more readily at low $\alpha$, precisely the pattern observed for $\alpha=0.5$ and $\xi\ge5$ in Section~\ref{sec:perf}. In this degenerate limit the boundary is in fact attainable: for $\alpha<1$, $dV=\xi V^{\alpha}\,dR_2^Q$ is a constant-elasticity-of-variance martingale that reaches $V=0$ in finite time with positive probability. When $\lambda>0$ and $\alpha>\tfrac12$, by contrast, the diffusion coefficient vanishes sufficiently rapidly near $V=0$, relative to the positive drift $\lambda$, that the boundary is unattainable, and no analogue of the CIR Feller restriction is required. Among the mean-reverting specifications, only for $\alpha=\tfrac12$, corresponding to the CIR specification, does the boundary become conditionally accessible, motivating the parameter restriction of Eq.~\eqref{eq:feller} enforced specifically for that case.

The stochastic volatility model introduces two Brownian risk factors, and hence the underlying alone is no longer sufficient to hedge an option. Another option, written on the same underlying, is therefore required. Applying the self-financing argument to a portfolio consisting of the two options and the underlying, and eliminating both stochastic terms, yields the quantity
\begin{align}
\frac{1}{\partial \Pi/\partial V}\left[\frac{\partial \Pi}{\partial t} + rS\frac{\partial \Pi}{\partial S} + \frac{1}{2}VS^2\frac{\partial^2 \Pi}{\partial S^2} + \rho\xi V^{\alpha+\frac{1}{2}}S\frac{\partial^2 \Pi}{\partial S\partial V} + \frac{1}{2}\xi^2 V^{2\alpha}\frac{\partial^2 \Pi}{\partial V^2} - r\Pi\right] = \beta(S,V,t,r),
\label{eq:beta}
\end{align}
where $-\beta$ is the risk-adjusted drift of the variance process, that is, its physical drift net of the \emph{market price of volatility risk} (the premium that investors require per unit exposure to the non-hedgeable volatility factor). Because it depends only on the market state $(S,V,t,r)$ and not on the payoff of a particular derivative, it is common to all claims written on the same underlying~\citep{garman1976diffusion,merton1973theory}. Following the standard affine specification of the volatility risk premium~\citep{hull1987pricing,heston1993closed}, its contribution can be absorbed into the drift of the variance process, yielding the risk-neutral drift $(\lambda+\mu V)$. Equation~\eqref{eq:beta} then reduces to the Merton--Garman pricing equation~\citep{garman1976diffusion,merton1973theory},
\begin{align}
\frac{\partial \Pi}{\partial t} + rS\frac{\partial \Pi}{\partial S} + (\lambda+\mu V)\frac{\partial \Pi}{\partial V} + \frac{1}{2}VS^2\frac{\partial^2 \Pi}{\partial S^2} \nonumber\\
+ \rho\xi V^{\alpha+\frac{1}{2}}S\frac{\partial^2 \Pi}{\partial S\partial V} + \frac{1}{2}\xi^2 V^{2\alpha}\frac{\partial^2 \Pi}{\partial V^2} = r\Pi.
\label{eq:merton_garman}
\end{align}

Equation~\eqref{eq:merton_garman} admits no closed-form solution in general. For $\alpha=\tfrac12$, the model reduces to Heston's stochastic volatility specification, which can be solved via Fourier inversion of its known characteristic function~\citep{heston1993closed}. For other values of $\alpha$ no closed-form characteristic function is available. For every $\alpha$, however, the equation depends quadratically on $x=\ln S$, so the asset-price path can be integrated out analytically and the pricing kernel admits a semi-analytical path-integral treatment~\citep{baaquie1997_path_integral_sv,baaquie2007quantum}. This motivates the numerical framework developed in the remainder of this work.

This paper makes four contributions. First, we develop a semi-analytical Propagator method that integrates out the asset-price path from the Merton--Garman path integral, reducing option pricing to a Monte Carlo integral over log-volatility paths alone. Comparing the two methods at matched statistical uncertainty, rather than at a fixed path count, the Propagator matches the accuracy of a 50{,}000-path Monte Carlo simulation using only 10{,}000 paths. This gives a 3.7--15-fold speedup and halves memory usage, with the largest gains for deep out-of-the-money contracts and long maturities. Second, we identify the method's main limitation: under strong volatility-of-volatility and low $\alpha$, heavy tails in the terminal log-price distribution, generated by the volatility dynamics, let the fixed spatial grid leak probability mass outside its boundaries, breaking Put--Call parity. We show that fixing this requires a boundary that scales with the variance level. Third, we run a sensitivity analysis showing that each model parameter shapes the implied volatility surface in a distinct and largely separable way. Fourth, we train neural network surrogates (PricerNet and IVNet) on Propagator-generated data. These replace each costly forward pricing step with a single network pass, enabling real-time calibration and closed-form Greeks via automatic differentiation. Applying this to sixteen trading days of S\&P 500 option chains, we compare four calibration objectives built for different market participants --- market makers, risk managers, structurers, and exotics desks --- and show that the choice of loss function changes which part of the volatility surface is fitted best.

The rest of the paper is organized as follows. Section~\ref{sec2} presents the Hamiltonian and path-integral representation of the Merton--Garman dynamics. Section~\ref{sec3} introduces the Propagator algorithm and the Euler--Maruyama Monte Carlo benchmark. Section~\ref{sec:perf} compares the accuracy and computational performance of the two algorithms. Section~\ref{sec5} presents the sensitivity analysis of the implied volatility surface. Section~\ref{sec6} describes the neural network surrogates and their closed-form Greeks. Section~\ref{sec7} calibrates the model to S\&P 500 data under four loss functions, and Section~\ref{sec:conclusion} concludes the paper.

\section{Hamiltonian and Feynman Path Integrals}
\label{sec2}

The absence of a closed-form solution for the general Merton--Garman equation motivates a reformulation that is suitable for numerical evaluation. Rather than discretizing the pricing PDE directly, we adopt the Hamiltonian and Feynman path-integral representation of stochastic-volatility models, which provides a probabilistic description of the pricing kernel and naturally leads to a Monte Carlo path-integral formulation. This approach is particularly advantageous here because the logarithmic transformation of the state variables maps the volatility boundary $V=0$ to $y\to-\infty$, so that simulated variances remain strictly positive (in practice $y$ is floored at $-30$; see Algorithms~\ref{alg:mc} and~\ref{alg:propagator}), and allows the asset-price degree of freedom to be integrated analytically, leaving a reduced path integral over the volatility process alone. The remainder of this section develops this representation, first for the Black--Scholes limit and then for the full Merton--Garman dynamics.

Before treating the full stochastic-volatility problem, it is instructive to recast the simpler Black--Scholes equation~\eqref{eq:bs} in the same language used throughout the remainder of this work. Writing $x=\ln S$ turns Eq.~\eqref{eq:bs} into a Schr\"odinger-type evolution equation $\partial_t \Pi = \hat{H}_{\mathrm{BS}}\,\Pi$, with
\begin{align}
\hat{H}_{\mathrm{BS}} = -\frac{\sigma^2}{2}\partial_x^2 + \left(\frac{\sigma^2}{2}-r\right)\partial_x + r,
\label{eq:HBS}
\end{align}
in which volatility plays the role of an inverse mass, the drift acts as a velocity-dependent potential, and $|\Pi\rangle$ is analogous to a Schr\"odinger wavefunction; the non-zero drift term makes $\hat{H}_{\mathrm{BS}}$ non-Hermitian~\citep{baaquie2007quantum}.

To pass from the Black--Scholes to the Merton--Garman case it is convenient to work in time-to-maturity rather than calendar time. Define $\tau = T - t$, so that $\tau$ runs from $\tau=0$ at expiry ($t=T$) backward to $\tau=T$ at inception ($t=0$), and consequently $\partial_t = -\partial_\tau$. The Merton--Garman equation~\eqref{eq:merton_garman} is recast in the same way by introducing logarithmic variables $x=\ln S$, $y=\ln V$; writing the evolution in $\tau$ rather than $t$ flips the sign relative to $\hat H_{\mathrm{BS}}$ above, giving $\partial_\tau \Pi = -\hat{H}_{\mathrm{MG}}\,\Pi$, where the Hamiltonian follows the quantum-finance formalism for stochastic-volatility models developed by~\citet{baaquie1997_path_integral_sv,baaquie2007quantum}
\begin{equation}
\begin{aligned}
\hat{H}_{\mathrm{MG}} &= -\frac{e^y}{2}\partial_x^2 -\!\left(r-\frac{e^y}{2}\right)\!\partial_x -\!\left(\lambda e^{-y}+\mu -\frac{\xi^2}{2}e^{2y(\alpha-1)}\right)\!\partial_y \\
&\quad -\rho\xi\,e^{y(\alpha-\frac{1}{2})}\partial_{xy} -\frac{\xi^2}{2}e^{2y(\alpha-1)}\partial_y^2+r,
\end{aligned}
\label{eq:HMG}
\end{equation}
which reduces to $\hat H_{\mathrm{BS}}$ (up to the constant volatility level) once the $y$-dependence is frozen and $\xi,\lambda,\mu\to0$; note that the sign difference between the $\partial_t\Pi=\hat H_{\mathrm{BS}}\Pi$ and $\partial_\tau\Pi=-\hat H_{\mathrm{MG}}\Pi$ forms is entirely due to this change of time variable, not a change in the operator convention. The option price is recovered as the convolution of the pricing kernel with the payoff. By the Feynman--Kac representation, the kernel is the risk-neutral transition density $p$, obtained from the solution operator of $\hat H_{\mathrm{MG}}$ with the Dirac-delta condition $p(x,y,0;x',y') = \delta(x-x')\,\delta(y-y')$ at expiry; the constant term $r$ in $\hat H_{\mathrm{MG}}$ contributes the discount factor,
\[
\Pi(\tau,x,y) = e^{-r\tau}\iint p(x,y,\tau;\,x',y')\,G(x',y')\,dx'\,dy', \quad e^{-r\tau}p=\langle x,y\,|\,e^{-\tau\hat{H}_{\mathrm{MG}}}\,|\,x',y'\rangle.
\]

Applying the path-integral construction of quantum mechanics~\citep{feynmanhibbs1965qmpi}, in its discretized (Trotter-product) formulation~\citep{das1993field}, the propagator is expressed as a discrete path integral over joint $(x,y)$ paths. Because the action is quadratic in $x$, the asset-price path can be integrated out analytically, reducing the problem to a path integral over $y(t)$ alone, following the Monte Carlo path-integration technique for simulating stochastic-volatility smiles introduced by~\citet{baaquie2000_simulation_sv_path_integration}:
\begin{equation}
p(x,y,\tau;\,x') = \int\mathcal{D}Y\;e^{\mathcal{S}_{\mathrm{eff}}[Y]}.
\label{eq:kernel}
\end{equation}
Here $p(x,y,\tau;x')\equiv\int p(x,y,\tau;x',y')\,dy'$ is the marginal density of the terminal log-price, which is all that a payoff $G(x')$ requires. This result is the foundation of the numerical method implemented in Section~\ref{sec3} and benchmarked in Section~\ref{sec:perf}, and accommodates general $\alpha$ and dividend yields via $r\mapsto r-q$ in the drift (the discount rate remains $r$).

\section{Numerical Algorithms and Implementation}\label{sec3}
Since Eq.~\eqref{eq:merton_garman} admits no closed-form solution for general values of $\alpha$, option prices must be computed numerically. In this section, we consider the pricing of vanilla European call options under the Merton--Garman dynamics~\eqref{sisdiffeq} using two complementary Monte Carlo-based approaches. The first is a conventional Euler--Maruyama simulation of the stochastic differential equations, while the second is a path-integral propagator method that exploits the analytical reduction of the pricing kernel of Section~\ref{sec2}, detailed in Section~\ref{subsec:mc_pi}. Comparing these approaches allows us to assess the computational efficiency and statistical accuracy of the propagator formulation relative to a standard Monte Carlo benchmark.

The first approach is a standard Euler--Maruyama Monte Carlo simulation of the underlying stochastic differential equations, following the numerical treatment of SDEs~\citep{kloedenplaten1992,higham2001} and the Monte Carlo framework for financial engineering described by~\citet{glasserman2004}. Since this method is well established and is used here solely as a benchmark, we do not provide a detailed derivation; instead, Algorithm~\ref{alg:mc} summarizes the main steps of its implementation. The Euler--Maruyama scheme provides a natural reference method due to its simplicity, robustness, and flexibility for extensions to more general, including path-dependent, payoff structures~\citep{glasserman2004}.

The second approach, the \emph{Propagator method}, implements the path-integral Monte Carlo technique of~\citet{baaquie2000_simulation_sv_path_integration}. It exploits the analytical integration over the $x$-path derived in~\eqref{eq:kernel} and extends it with a closed-form estimate of pricing uncertainty (Section~\ref{subsec:mc_pi}), as detailed below.

\subsection{Monte Carlo Path Integral Approach}
\label{subsec:mc_pi}

Starting from~\eqref{eq:kernel}, the pricing kernel is evaluated by Monte Carlo sampling of the log-volatility path alone. We denote the current log-price by $x=\ln S$ and the terminal log-price at which the payoff is evaluated by $x'=\ln S_T$.

Although the pricing kernel is naturally written in time-to-maturity $\tau=T-t$, the log-volatility path is simulated forward in calendar time, starting from $y_0=\ln V_0$ at the valuation date and ending at maturity, exactly as in Algorithm~\ref{alg:propagator}. With $N$ time steps of size $\varepsilon=\tau/N$, the Euler--Maruyama discretization of the log-volatility dynamics is
\begin{equation}
\delta y_i \equiv y_{i+1}-y_i = \mu_i^y\,\varepsilon + \xi e^{y_i(\alpha-1)}\sqrt{\varepsilon}\,Z_i, \qquad \mu_i^y \equiv \lambda e^{-y_i}+\mu-\frac{\xi^2}{2}e^{2y_i(\alpha-1)}, \qquad Z_i\sim\mathcal{N}(0,1),
\end{equation}
with corresponding step-wise transition density
\begin{equation}
f_i(y_i) = \frac{e^{y_i(1-\alpha)}}{\sqrt{2\pi\varepsilon}\,\xi}\exp\left(-\frac{\varepsilon}{2\xi^2}e^{2y_i(1-\alpha)}\left(\frac{\delta y_i}{\varepsilon}-\mu_i^y\right)^2\right).
\end{equation}
The joint density over the full path $Y=\{y_1,\dots,y_{N}\}$, given $y_0$, is then
\begin{equation}
p(Y) = \prod_{i=0}^{N-1} f_i(y_i) = \left(\prod_{i=0}^{N-1}\frac{e^{y_i(1-\alpha)}}{\sqrt{2\pi\varepsilon}\,\xi}\right) e^{\mathcal{S}_0}, \qquad \mathcal{S}_0 = -\frac{\varepsilon}{2\xi^2}\sum_{i=0}^{N-1}e^{2y_i(1-\alpha)}\left(\frac{\delta y_i}{\varepsilon}-\mu_i^y\right)^2.
\label{eq:S0}
\end{equation}
Since $Y$ is generated by direct simulation of the recursion above, samples are already drawn with probability $p(Y)$; hence $\mathcal{S}_0$ never needs to be evaluated explicitly in the implementation, only the conditional term $g(Y)$ described below.

Conditional on the volatility path $Y$, the terminal log-price is Gaussian; this conditional-Gaussian structure also underlies the classical mixing formula for stochastic-volatility option prices~\citep{hull1987pricing,romano1997contingent,willard1997calculating}. Only two scalar accumulators need to be stored per path,
\begin{equation}
t_1=\sum_{i=0}^{N-1}e^{y_i},
\qquad
t_2=\sum_{i=0}^{N-1}e^{y_i(3/2-\alpha)}\left(\frac{\delta y_i}{\varepsilon}-\mu_i^y\right).
\end{equation}
The first accumulator, $t_1$, is the discretized integrated variance and controls the conditional variance of the terminal log-price. The second, $t_2$, is the path functional generated by the mixed derivative term in the Merton--Garman operator, and encodes the effect of the correlation between the asset and volatility shocks. Since $\delta y_i/\varepsilon-\mu_i^y=\xi e^{y_i(\alpha-1)}Z_i/\sqrt{\varepsilon}$, the accumulator $T_2^{(k)}$ of Algorithm~\ref{alg:propagator}, where the update is written as $y\Leftarrow y+\mu_{\mathrm{drift}}-dW$, equals $-t_2$.

These two path functionals determine
\begin{equation}
\mathcal{S}_1
=
-\frac{
\left[
x-x'+(r-q)\tau
-\varepsilon
\left(
\frac{t_1}{2}
-\frac{\rho}{\xi}t_2
\right)
\right]^2
}
{
2\varepsilon(1-\rho^2)t_1
},
\label{eq:S1}
\end{equation}
so that the conditional transition density, obtained by integrating out the asset-price path analytically, is
\begin{equation}
g(Y)
=
\frac{e^{\mathcal{S}_1}}
{
\sqrt{
2\pi\,\varepsilon\,(1-\rho^2)t_1
}
}.
\end{equation}
The quantity $\mathcal{S}_1$ measures the deviation of the terminal log-price $x'$ from the path-dependent conditional drift, normalized by the conditional variance generated by the integrated volatility along the trajectory. Averaging over sampled volatility paths gives the full transition kernel,
\begin{equation}
p(x,y,\tau;x')
=
\int DY\,p(Y)\,g(Y),
\end{equation}
realized in practice as a Monte Carlo average of $g(Y)$ over simulated paths, since $p(Y)$ is already respected by the simulation itself.

The option price is obtained by convolution of the transition kernel with the payoff function. For a European call option with payoff
\[
G(x')=\max(e^{x'}-K,0),
\]
the price is given by
\begin{equation}
\Pi(x,y,\tau)
=
e^{-r\tau}\int dx'\,G(x')\,p(x,y,\tau;x').
\end{equation}
On a uniform grid of $N_X$ points on $[x_{\min},x_{\max}]$, with spacing $h=(x_{\max}-x_{\min})/(N_X-1)$ ($\Delta x$ in Algorithm~\ref{alg:propagator}), this becomes
\begin{equation}
\Pi(x,y,\tau)
\approx
e^{-r\tau}h\sum_j G(x'_j)\,p(x,y,\tau;x'_j).
\end{equation}

Assuming uncorrelated path contributions and neglecting covariance between grid points, the propagated Monte Carlo uncertainty can be estimated analytically from the sampled paths:
\begin{equation}
\delta \Pi(x,y,\tau)
\approx
h
\sqrt{
\sum_{x'}
\left(
\frac{p(x,y,\tau;x')}{\sqrt{M}}\,G(x')
\right)^2
},
\label{eq:price_error}
\end{equation}
where $M$ denotes the number of Monte Carlo paths. This expression follows from the variance of the Monte Carlo estimator after analytical integration over the asset-price coordinate.

Implied volatility is recovered by Newton--Raphson inversion of the Black--Scholes formula. The corresponding uncertainty is obtained by propagating the price error through the inverse pricing map using the delta method~\citep{Casella2002,glasserman2004}:
\begin{equation}
\delta\sigma_{\mathrm{imp}}
\approx
\frac{\delta \Pi_{\mathrm{Model}}}
{\left|\mathrm{vega}(\sigma_{\mathrm{imp}})\right|},
\qquad
\mathrm{vega}
=
e^x\phi(d_1)\sqrt{\tau},
\qquad
d_1 = \frac{x-\ln K+\left(r-q+\tfrac{1}{2}\sigma_{\mathrm{imp}}^2\right)\tau}{\sigma_{\mathrm{imp}}\sqrt{\tau}},
\label{eq:iv_uncertainty}
\end{equation}
where $\phi$ denotes the standard normal density and $d_1$ is the usual Black--Scholes quantity, evaluated here at the current log-price $x=\ln S_0$ and the recovered implied volatility $\sigma_{\mathrm{imp}}$. The complete procedure is summarised in Algorithm~\ref{alg:propagator}.

\section{Numerical Performance Assessment}
\label{sec:perf}

Having introduced the two numerical pricing approaches, we now compare their accuracy and computational performance. The objective is twofold: first, to characterize the numerical errors affecting the Propagator method and identify parameter regimes where they become significant; second, to evaluate its computational efficiency relative to the Euler--Maruyama Monte Carlo benchmark. The comparison considers statistical accuracy, execution time, and memory requirements, providing an assessment of the practical advantages and limitations of the Propagator approach.

\subsection{Numerical Accuracy of the Propagator}
\label{subsec:computational_efficiency}

To assess the practical performance of the Monte Carlo Path Integral approach (the Propagator method, for short), we benchmark it against conventional Monte Carlo simulation under comparable statistical accuracy. Rather than comparing the two approaches at fixed numbers of simulated paths, we measure the computational cost required by each method to achieve the same target pricing uncertainty~\citep{glasserman2004}.

The benchmark considers spatial grids of $N_X\in[100,1000]$ terminal log-price points and Monte Carlo sample sizes for the Propagator method of $N_{\mathrm{prop}}\in[500,20000]$, covering parameter regimes characterized by $\alpha\in[0.5,1.0]$, $\xi\in[1.0,10.0]$, and moneyness $K/S_0\in[0.8,1.2]$. Unless otherwise stated, all results in this section use the baseline market parameters $S_0=100$, $r=0.05$, and $T=1$ year; the one exception is the maturity sweep of Figure~\ref{fig:maturity_impact}, where $T$ itself is varied over $T\in\{\tfrac{1}{12},\dots,1\}$ to isolate its effect on pricing uncertainty. The Euler--Maruyama Monte Carlo benchmark is computed using $50\,000$ simulated paths. Throughout this comparison, the variance process is considered in the non-mean-reverting limit $\lambda=\mu=0$, thereby isolating the influence of the diffusion exponent $\alpha$ and the volatility-of-volatility parameter $\xi$ on the relative performance of the numerical methods; the effect of mean reversion on the implied-volatility surface, using the mean-reverting baseline of Section~\ref{sec5}, is examined separately there.

\subsubsection{Sampling and Integration Errors}

Before analysing computational performance, we first quantify the two sources of numerical error affecting the Propagator method. The first is the Monte Carlo sampling error, which arises from estimating the propagator using a finite number of sampled volatility trajectories. The second is the deterministic integration error, associated with the truncation of the log-price domain and the spatial discretization of the payoff convolution.

The Monte Carlo sampling error scales as $\mathcal{O}(N_{\mathrm{prop}}^{-1/2})$ and decreases with the number of sampled paths. The deterministic integration error originates from two numerical approximations: the replacement of the infinite log-price domain by a finite interval $[x_{\min},x_{\max}]$ and the discretization of the payoff convolution on a finite spatial grid. Since these two effects cannot be separated directly in the numerical implementation, we monitor their combined impact through the Put--Call parity residual,
\begin{equation}
\left|
(C_{\mathrm{prop}}-P_{\mathrm{prop}})
-
(S_0-Ke^{-rT})
\right|,
\label{pcp}
\end{equation}
which should converge towards zero as the spatial resolution $N_X$ is increased and the integration domain is sufficiently wide.

To ensure that the subsequent performance analysis is performed in a controlled numerical regime, we first investigate the sensitivity of the Propagator method to the spatial discretization. In particular, we verify whether the selected grid resolution provides sufficient accuracy for both regular and challenging stochastic-volatility configurations. We consider representative parameter regimes covering a baseline case with moderate volatility fluctuations and stress cases associated with stronger stochastic effects and heavy-tailed distributions.

\begin{figure}[htbp]
    \centering
    \begin{minipage}{0.48\textwidth}
        \centering
        \includegraphics[width=\linewidth]{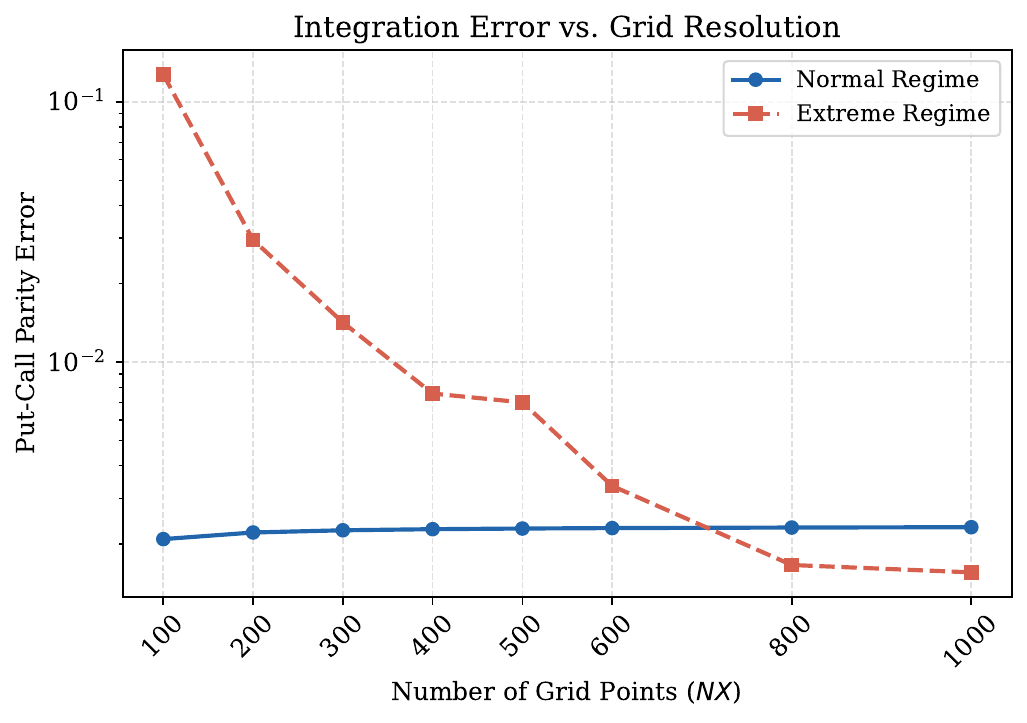}
        \caption{Impact of spatial discretization on integration error.}
        \label{fig:grid_convergence}
    \end{minipage}\hfill
    \begin{minipage}{0.48\textwidth}
        \centering 
        \includegraphics[width=\linewidth]{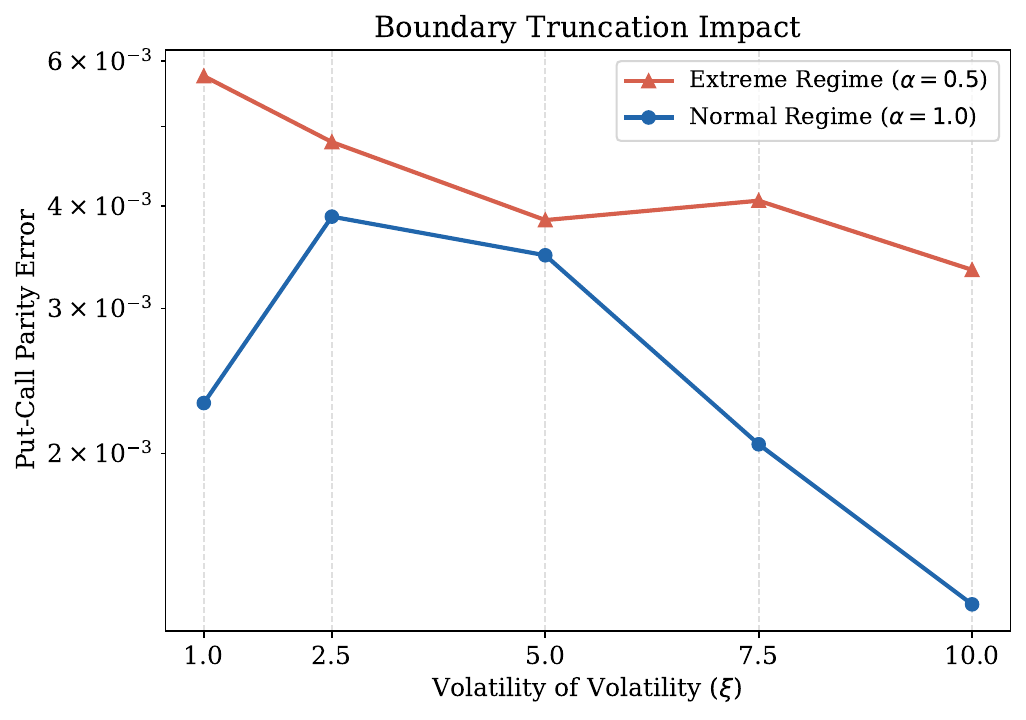}
        \caption{Boundary truncation impact across extreme volatility regimes.}
        \label{fig:truncation_impact}
    \end{minipage}
\end{figure}

In Figure~\ref{fig:grid_convergence}, we plot the Put--Call parity residual defined in Eq.~\eqref{pcp} as a function of the spatial resolution $N_X$. We consider two representative classes of parameters: a baseline regime with $\alpha=1.0$ and $\xi=1.0$, and stress regimes characterized by $\alpha=0.5$ and $\xi\geq5$.

For the baseline regime, the Put--Call parity residual remains approximately constant over the range $N_X=100$ to $N_X=1000$, with values around $\mathcal{O}(10^{-3})$. This indicates that the spatial discretization is already sufficiently fine at the considered resolutions and that further grid refinement provides only marginal improvements. In this regime, the remaining discrepancy is dominated by effects other than the Monte Carlo sampling error.

In contrast, the stress regimes exhibit a substantially different behaviour. For low values of $\alpha$ and large volatility-of-volatility $\xi$, the volatility distribution develops pronounced heavy tails~\citep{bouchaud_potters2000_theory_of_financial_risks}. As a consequence, a fixed integration domain may exclude a significant fraction of the probability mass, leading to larger deviations from Put--Call parity. Increasing $N_X$ improves the representation of the payoff convolution inside the integration interval and progressively reduces the residual; however, convergence is ultimately limited by the chosen domain boundaries. These results demonstrate that highly volatile regimes require not only finer spatial discretization but also adaptive enlargement of the integration domain, for example through volatility-dependent boundary selection~\citep{glasserman2004}.

Figure~\ref{fig:truncation_impact} isolates the effect of $\xi$ directly, at fixed grid resolution, by plotting the same Put--Call parity residual against the volatility-of-volatility for the normal ($\alpha=1.0$) and extreme ($\alpha=0.5$) regimes. At low $\xi$, the extreme regime already shows a markedly larger residual than the normal regime, consistent with the heavier tails generated by the lower diffusion exponent even before $\xi$ is increased. Both curves are non-monotonic over the swept range rather than increasing smoothly with $\xi$; we attribute this to finite Monte Carlo sampling noise in the parity residual itself, superimposed on the underlying boundary-truncation trend, rather than to a genuine non-monotonic dependence on $\xi$. The gap between the two regimes nonetheless persists across the full range, confirming that the diffusion exponent $\alpha$, not just $\xi$, is a first-order driver of the truncation error documented here.

\begin{figure}[htbp]
    \centering
    \begin{minipage}{0.48\textwidth}
        \centering
        \includegraphics[height=5.5cm]{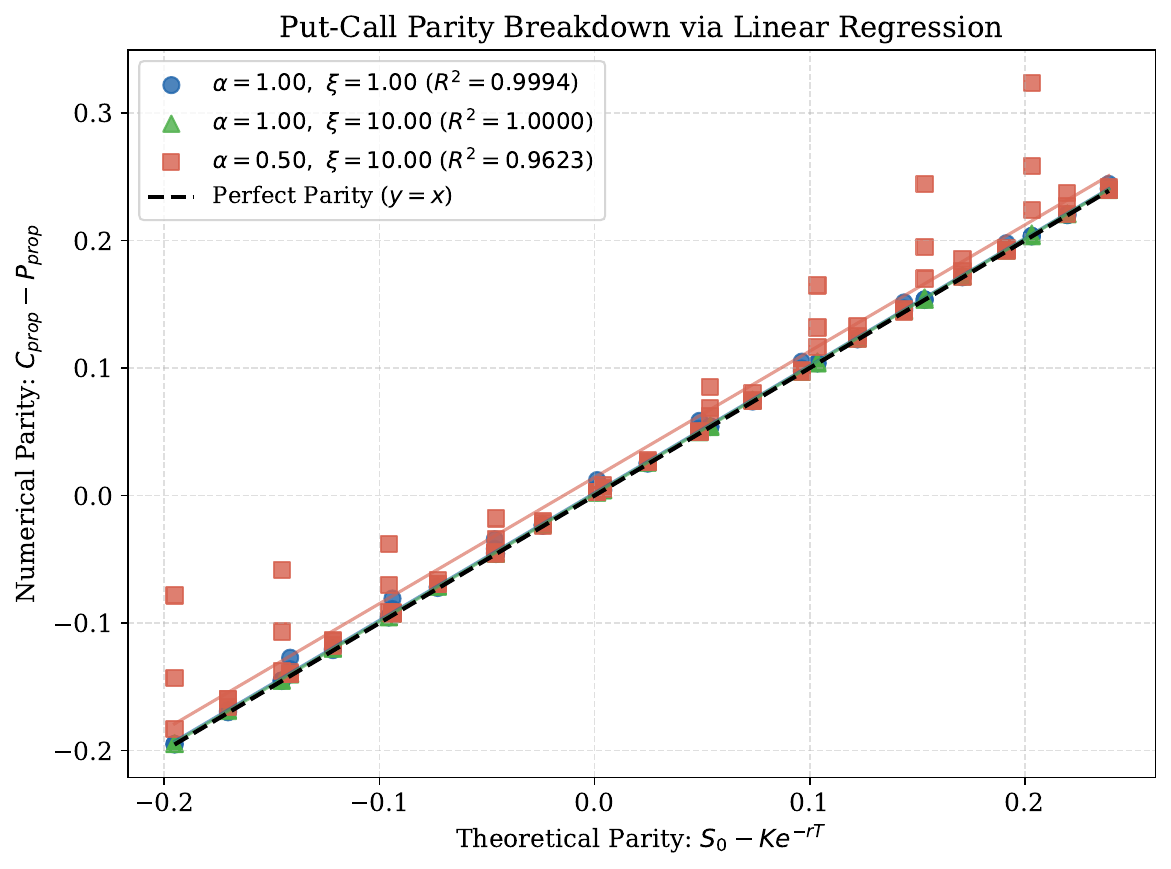}
        \caption{Linear regression of Put--Call parity, demonstrating heavy-tail deviations.}\label{fig:parity_regression}
    \end{minipage}\hfill
    \begin{minipage}{0.48\textwidth}
        \centering
        \includegraphics[height=5.5cm]{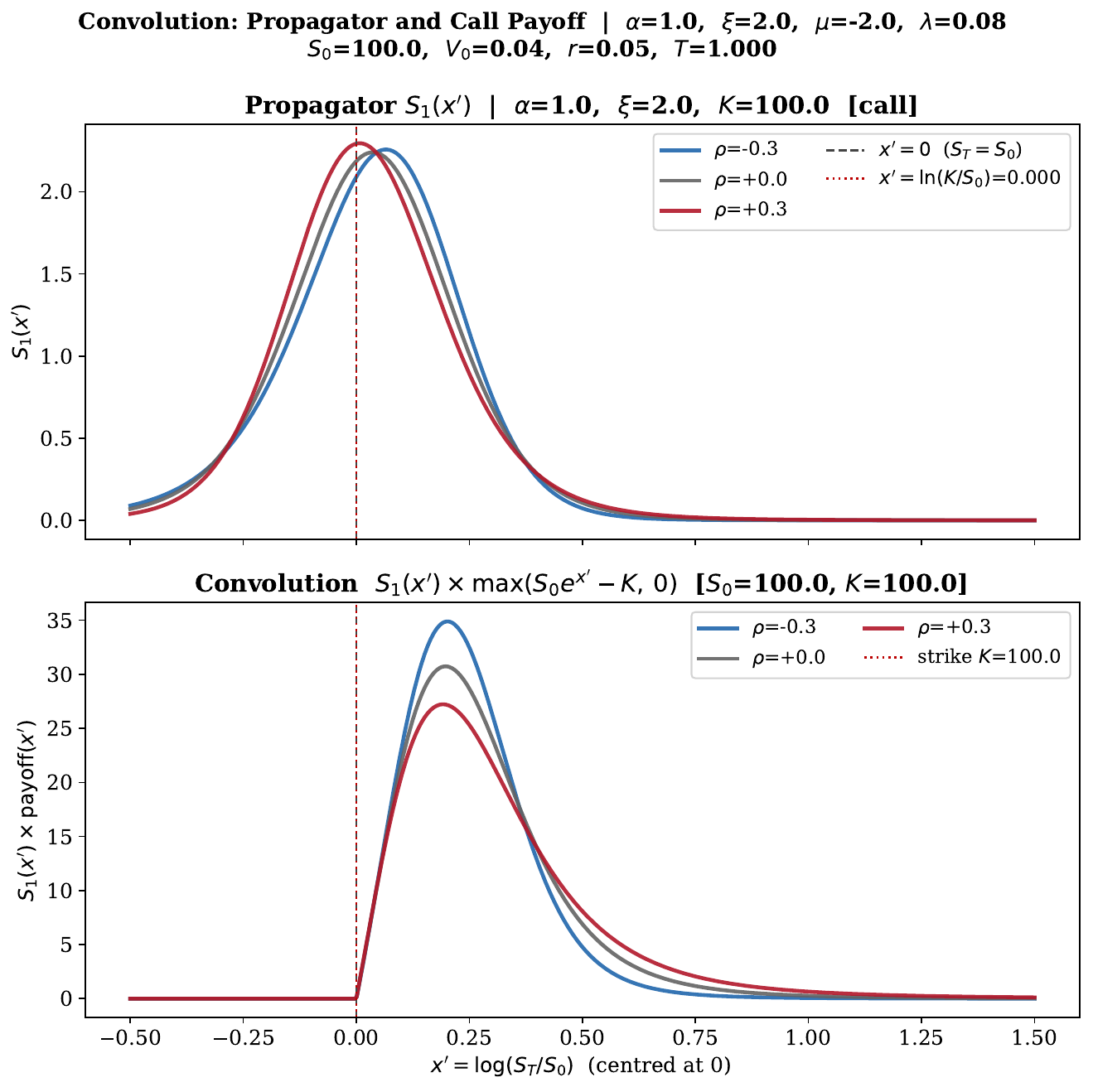}
        \caption{Top: the pricing kernel $p(x',x)$ as a function of $x'=\ln S'$. Bottom: the convolution integrand $p(x',x)\,\max(e^{x'}-K,\,0)$. Multiplying by the call payoff shifts weight into the right tail, producing a heavy-tailed integrand whose accurate numerical integration requires a sufficiently wide and fine spatial grid.}
        \label{fig:convolution_tails}
    \end{minipage}
\end{figure}

Figure~\ref{fig:parity_regression} provides a geometric illustration of this behaviour. The baseline results remain close to the ideal $y=x$ relation, with $R^2\simeq1$, indicating negligible parity violations. In contrast, stress-regime results display a systematic deviation from the parity line, reflecting the effect of heavy tails and finite-domain truncation. Figure~\ref{fig:convolution_tails} further illustrates the underlying numerical challenge: heavy-tailed distributions require a wide integration domain, whereas the narrow central peak of the propagator requires a fine spatial resolution. These competing requirements make a uniform fixed grid inefficient for extreme stochastic-volatility regimes.

\subsection{Statistical Efficiency}

\begin{figure}[htbp]
    \centering
    \begin{minipage}{0.48\textwidth}
        \centering
        \includegraphics[width=\linewidth]{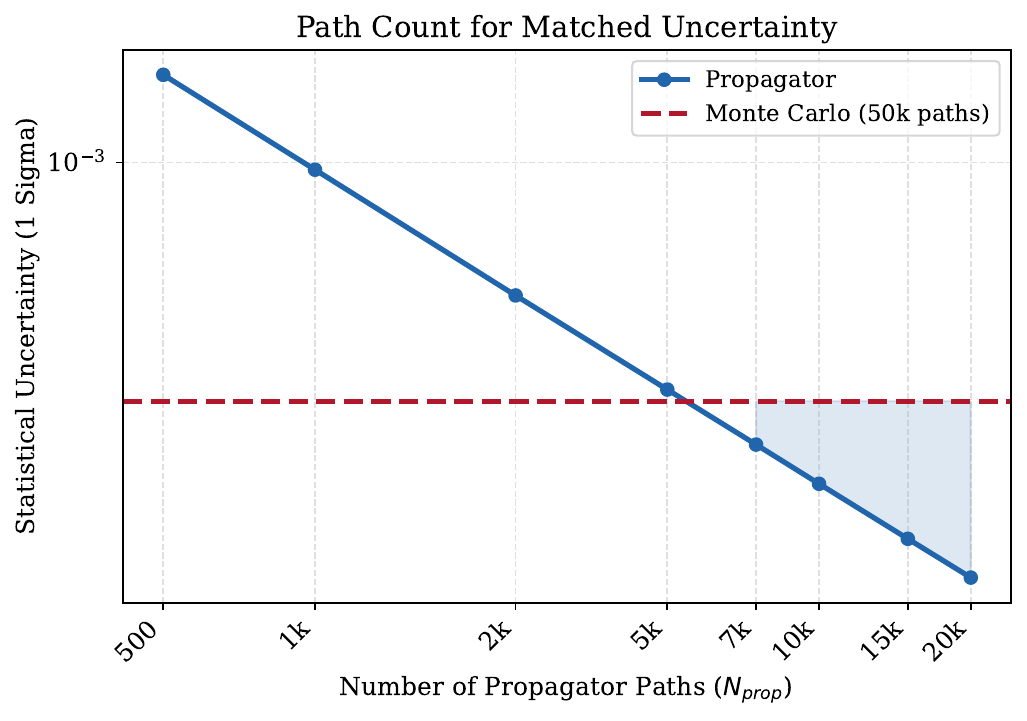}
        \caption{Path count required by the Propagator to match the statistical uncertainty of a 50,000-path Monte Carlo baseline.}
        \label{fig:uncertainty_equivalence}
    \end{minipage}\hfill
    \begin{minipage}{0.48\textwidth}
        \centering
        \includegraphics[width=\linewidth]{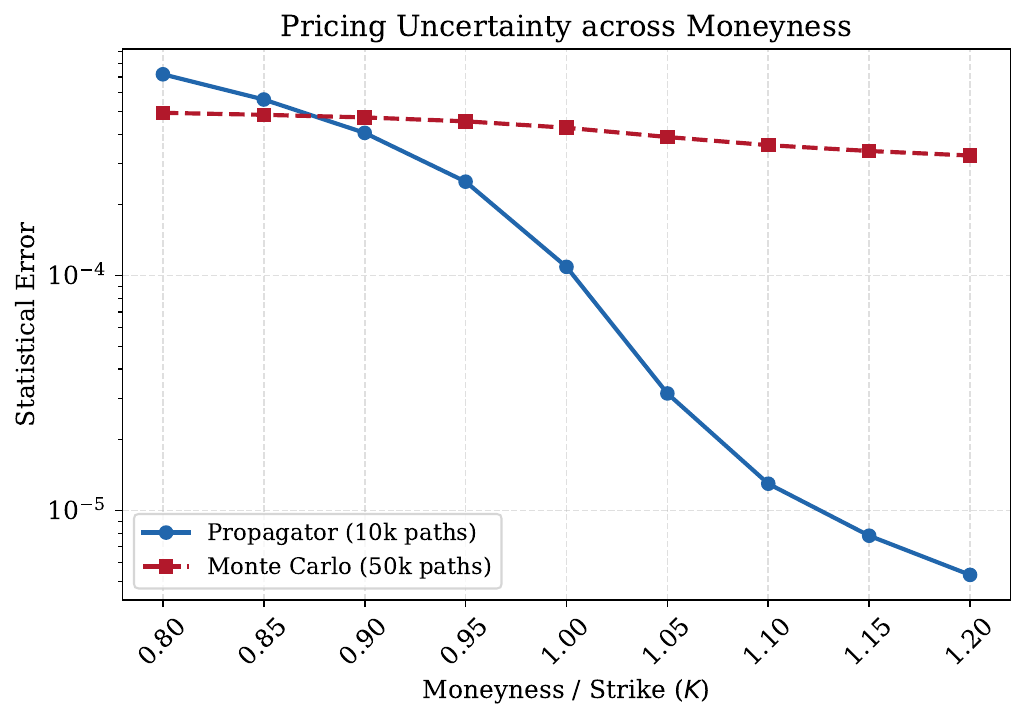}
        \caption{Global mean pricing uncertainty across moneyness regimes.}
        \label{fig:error_vs_strike}
    \end{minipage}
\end{figure}

As shown in Figure~\ref{fig:uncertainty_equivalence}, the Propagator achieves the same Monte Carlo standard error as a $50{,}000$-path Euler--Maruyama Monte Carlo simulation using only $10{,}000$ sampled volatility paths. This advantage is particularly pronounced for deep out-of-the-money options (Figure~\ref{fig:error_vs_strike}). In standard Monte Carlo, option values are estimated from increasingly rare positive payoffs, leading to large estimator variance in the tails. By contrast, the Propagator evaluates the conditional payoff over the entire spatial grid after analytically integrating out the asset-price degree of freedom, allowing the uncertainty associated with the sampled volatility trajectories to be estimated analytically after the conditional integration.

\begin{figure}[htbp]
    \centering
    \begin{minipage}{0.48\textwidth}
        \centering
        \includegraphics[width=\linewidth]{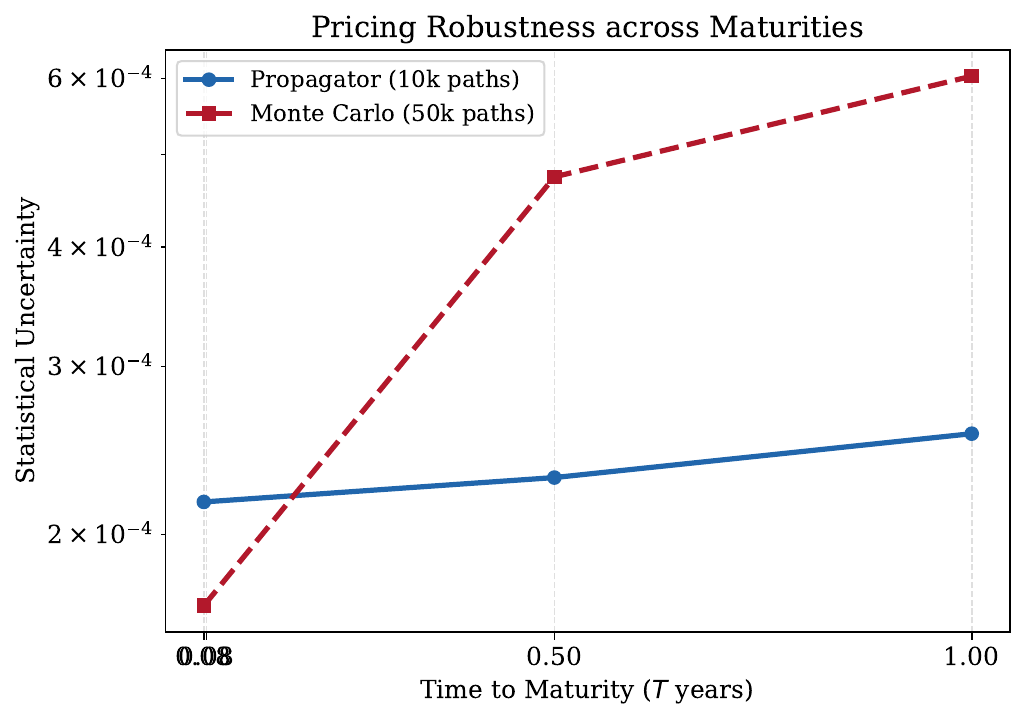}
        \caption{Pricing uncertainty vs.\ time to maturity. The Propagator uncertainty (solid) remains nearly flat while Monte Carlo uncertainty (dashed) grows by a factor of ${\sim}4$ from $T=\tfrac{1}{12}$ to $T=1$.}
        \label{fig:maturity_impact}
    \end{minipage}\hfill
    \begin{minipage}{0.48\textwidth}
        \centering
        \includegraphics[width=\linewidth]{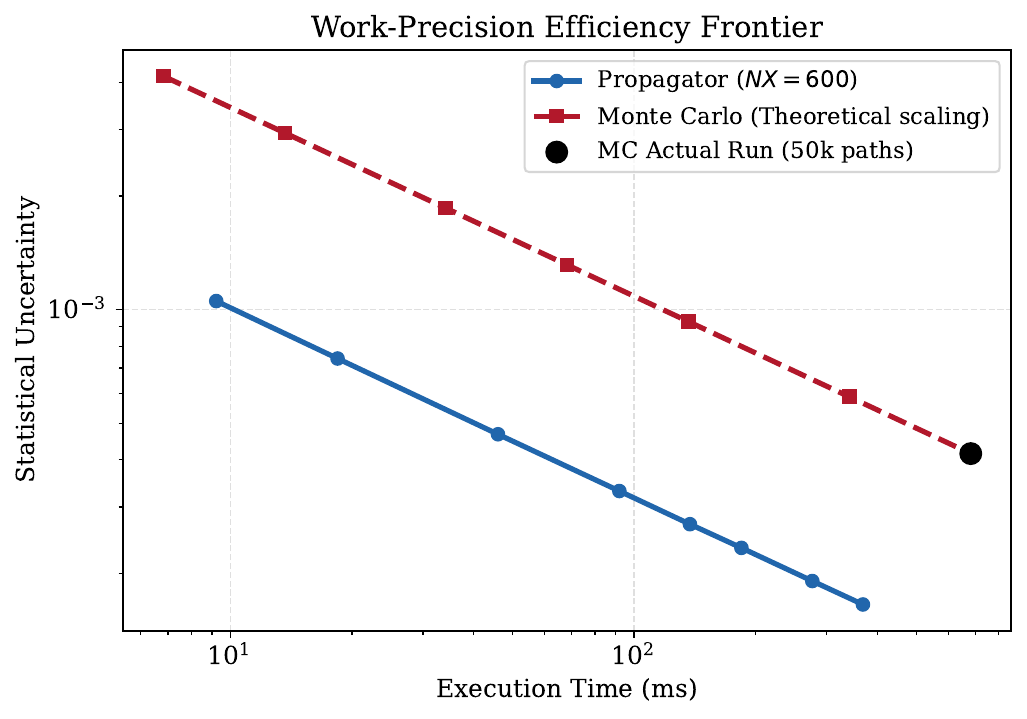}
        \caption{Work-precision efficiency frontier (log--log). Both methods share the same $\mathcal{O}(1/\sqrt{N})$ convergence slope, but the Propagator curve is uniformly shifted left and downward, achieving lower uncertainty at strictly lower execution time across the entire frontier.}
        \label{fig:work_precision}
    \end{minipage}
\end{figure}

Figure~\ref{fig:work_precision} extends the comparison to wall-clock time, showing that, for the same computational cost, the Propagator consistently achieves lower standard error than standard Monte Carlo across the entire work--precision frontier. For the parameter configurations considered here, Figure~\ref{fig:maturity_impact} shows that the Monte Carlo standard error increases by nearly a factor of four as the maturity grows from $T=\tfrac{1}{12}$ to $T=1$, whereas the Propagator exhibits only a weak dependence on maturity because the integration over the asset-price coordinate is performed analytically.

Note that Figure~\ref{fig:uncertainty_equivalence} illustrates a single equal-uncertainty crossover point ($10{,}000$ Propagator paths matching the $50{,}000$-path Monte Carlo baseline), not a general equivalence between the two methods; the underlying $\mathcal{O}(1/\sqrt{N})$ convergence rate is common to both, but the Propagator curve is uniformly shifted to lower uncertainty at fixed path count, as quantified below.

\subsection{Computational Cost: Runtime and Memory}
\label{memory}

Both methods were implemented in C++~\citep{joshi2004}, so that their timings are directly comparable. Reported timings and memory figures are averages taken over the full parameter sweep (77{,}760 configurations spanning $T$, $\alpha$, $\xi$, $\rho$, and $K$).

\begin{figure}[htbp]
    \centering
    \begin{minipage}{0.48\textwidth}
        \centering
        \includegraphics[width=\linewidth]{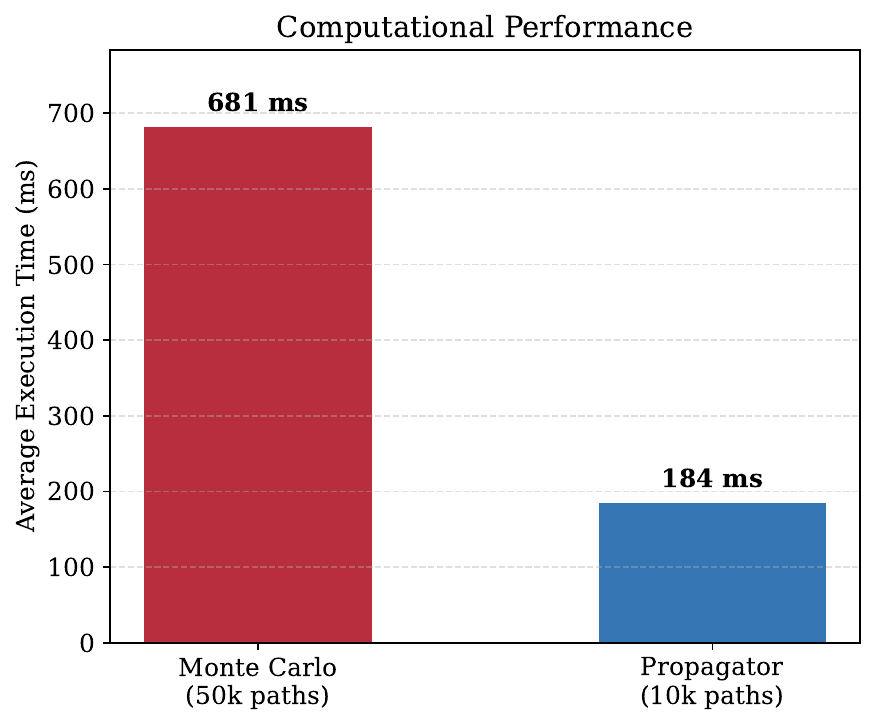}
        \caption{Execution time speedup for equivalent statistical accuracy.}
        \label{fig:execution_time}
    \end{minipage}\hfill
    \begin{minipage}{0.48\textwidth}
        \centering
        \includegraphics[width=\linewidth]{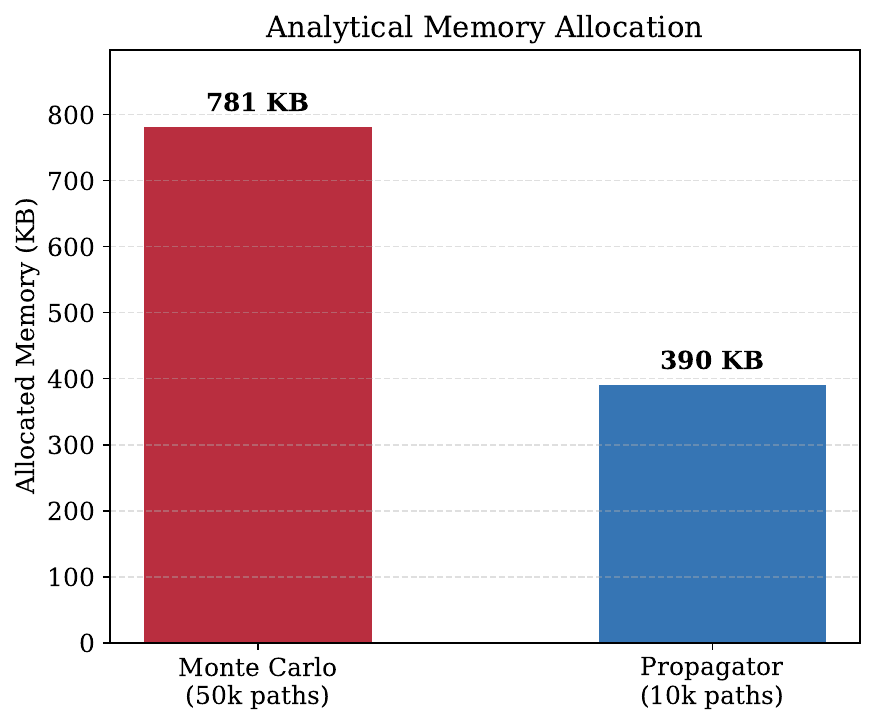}
        \caption{Analytical heap memory allocation footprint comparison.}
        \label{fig:memory_allocation}
    \end{minipage}
\end{figure}

The $50{,}000$-path Euler--Maruyama Monte Carlo simulation required, on average, $681\,\mathrm{ms}$, whereas the Propagator (with $N_{\mathrm{prop}}=10{,}000$, $N_X=600$) required only $184\,\mathrm{ms}$ while achieving a comparable statistical uncertainty of $\mathcal{O}(10^{-4})$. For a target uncertainty of $\mathcal{O}(10^{-4})$, only $2{,}500$ sampled paths are required, reducing the execution time to $46\,\mathrm{ms}$. This corresponds to a speedup of approximately $3.7\times$ to $15\times$ relative to the Monte Carlo benchmark (Figure~\ref{fig:execution_time}).

The memory requirement of the Euler--Maruyama implementation considered here scales as $\mathcal{O}(N_{\mathrm{MC}})$ because the current state $(x,y)$ of every simulated path is stored simultaneously (two double-precision values per path), amounting to approximately $781\,\mathrm{KB}$ for $N_{\mathrm{MC}}=50{,}000$. The Propagator stores five per-path arrays of length $N_{\mathrm{prop}}$ (the accumulators and Gaussian coefficients of Algorithm~\ref{alg:propagator}), corresponding to approximately $390\,\mathrm{KB}$ for $N_{\mathrm{prop}}=10{,}000$, a twofold reduction in memory usage at matched uncertainty (Figure~\ref{fig:memory_allocation}). Both footprints grow linearly with the number of paths; an Euler--Maruyama implementation that accumulates payoffs path by path, as in Algorithm~\ref{alg:mc}, would require only $\mathcal{O}(1)$ memory. The combination of lower computational cost and reduced memory footprint makes the Propagator particularly well suited for applications requiring rapid option valuation or the generation of large training datasets.

\section{Parameter Sensitivity of the Implied Volatility Surface}
\label{sec5}

We conduct a systematic sensitivity analysis to investigate how the parameters of the Merton--Garman model shape the implied volatility surface. Rather than varying parameters independently without interpretation, we organize the analysis according to their dominant effects on the volatility surface: the overall volatility level, the asymmetry of the smile, and its curvature and tail behaviour. Unless otherwise stated, the implied volatility smiles are computed at a fixed maturity $T=1$ year, over the moneyness range $K/S_0\in[0.80,1.30]$, with $S_0=100$, $r=5\%$, and baseline parameters
\[
(\sigma_0,\rho,\xi,\alpha,\lambda,\mu)=(20\%,\,-0.5,\,2.0,\,1.00,\,0.08,\,-2.0).
\]
This one-factor-at-a-time analysis allows the isolated role of each model parameter to be identified.

\subsection{Volatility Level and Long-Term Variance}

\begin{figure}[htbp]
    \centering
    \includegraphics[width=\textwidth]{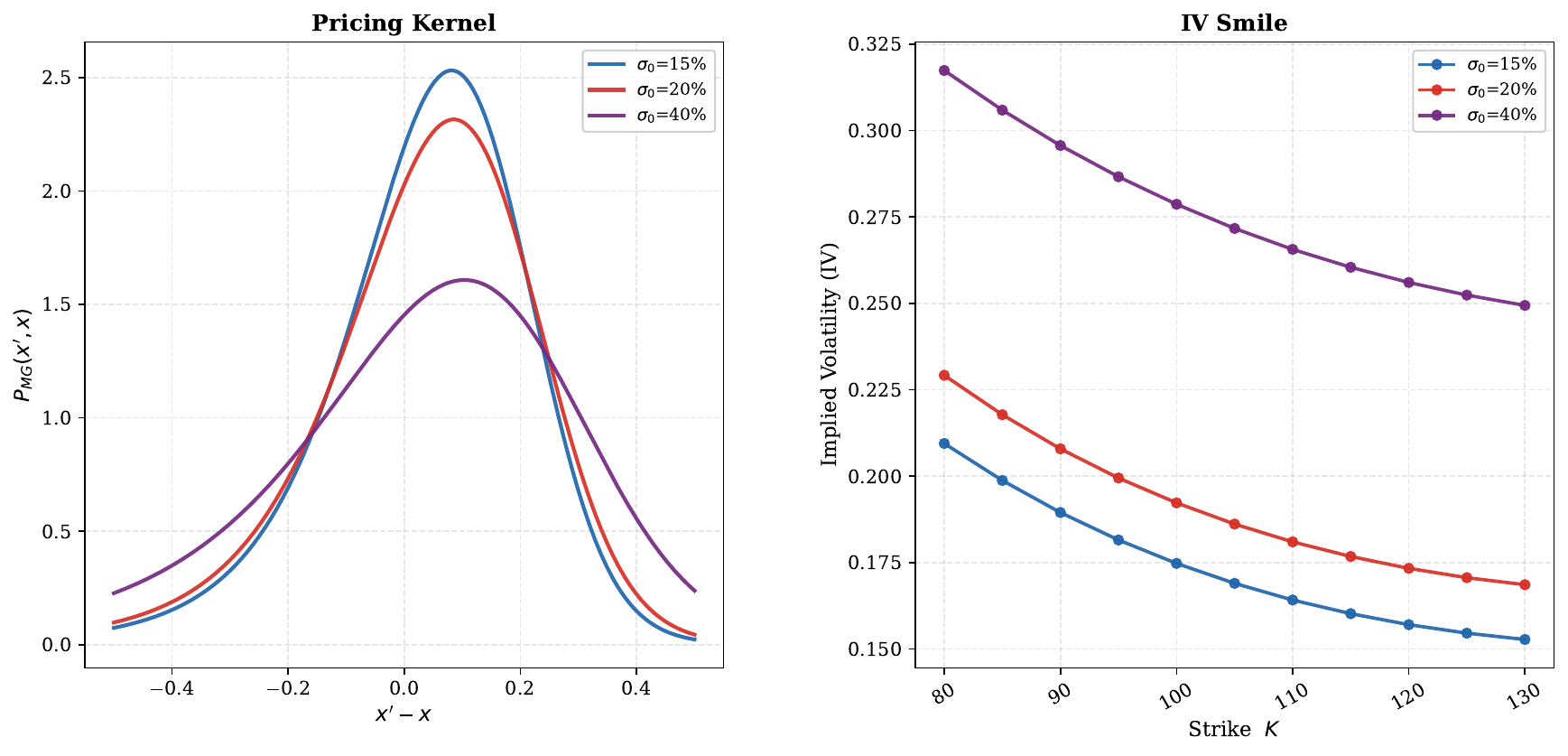}
    \caption{Impact of $\sigma_0$ on the IV surface. Varying $\sigma_0$ acts primarily as a vertical shift, determining the initial variance level of the volatility surface.}
    \label{fig:param_sigma0}
\end{figure}

The initial variance and the mean-reversion parameters determine the overall level of the implied volatility surface and its dependence on maturity. The parameter $\sigma_0$ ($V_0=\sigma_0^2$) acts primarily as a vertical shift parameter (Figure~\ref{fig:param_sigma0}), setting the instantaneous variance level without substantially modifying the shape of the volatility smile.

For short maturities, the implied volatility remains closely anchored to the initial volatility $\sigma_0$, as the dynamics have insufficient time to modify the initial variance state. For longer maturities, the impact of the initial condition gradually decreases and the volatility surface becomes increasingly influenced by the long-term variance level determined by the mean-reversion parameters,
\[
V^*=-\frac{\lambda}{\mu},
\]
with $\lambda>0$ and $\mu<0$.

\begin{figure}[htbp]
    \centering
    \includegraphics[width=\textwidth]{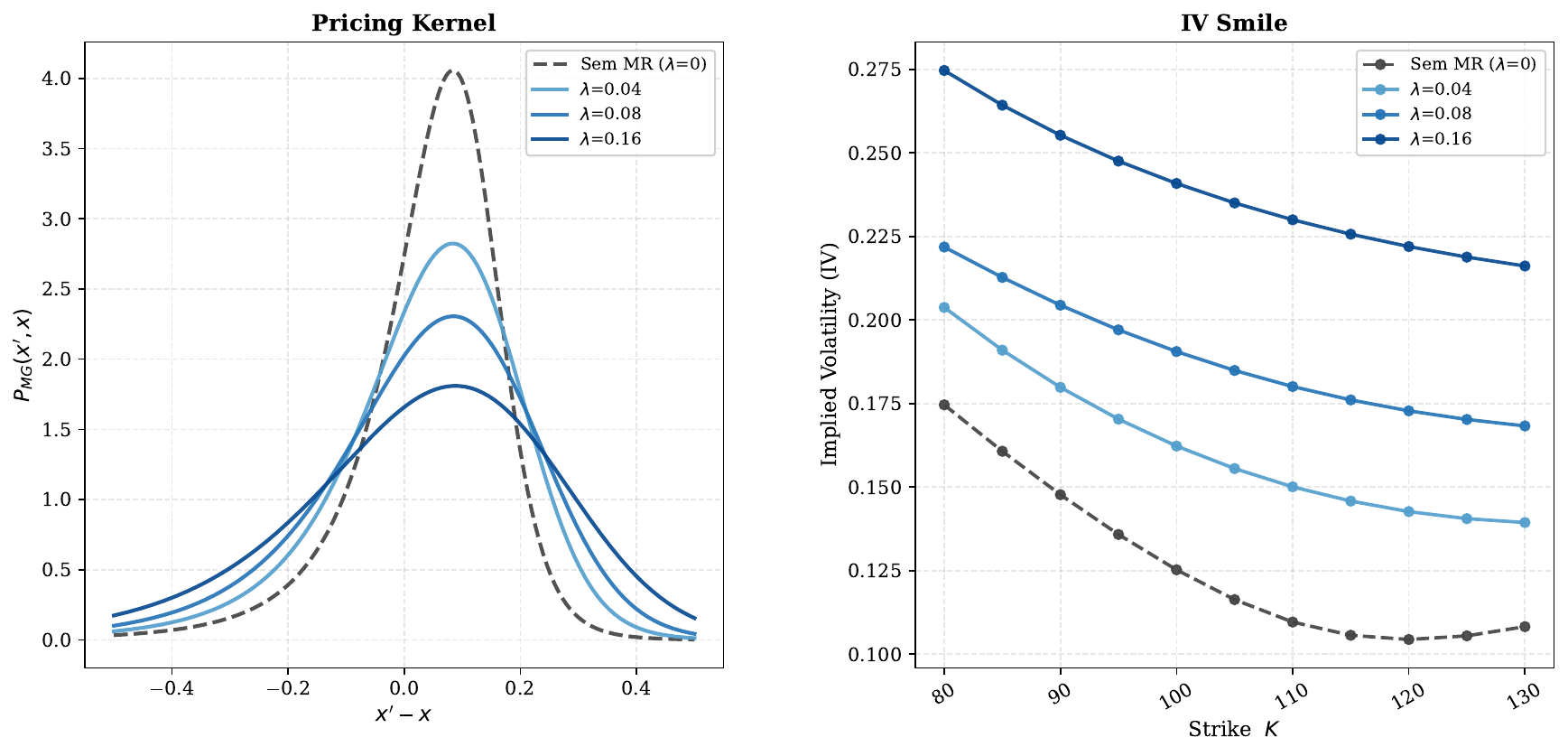}
    \caption{Effect of $\lambda$ on the pricing kernel and IV smile. Increasing $\lambda$ raises the long-term variance level and shifts the implied volatility surface upward.}
    \label{fig:param_lambda_sweep}
\end{figure}

\begin{figure}[htbp]
    \centering
    \includegraphics[width=\textwidth]{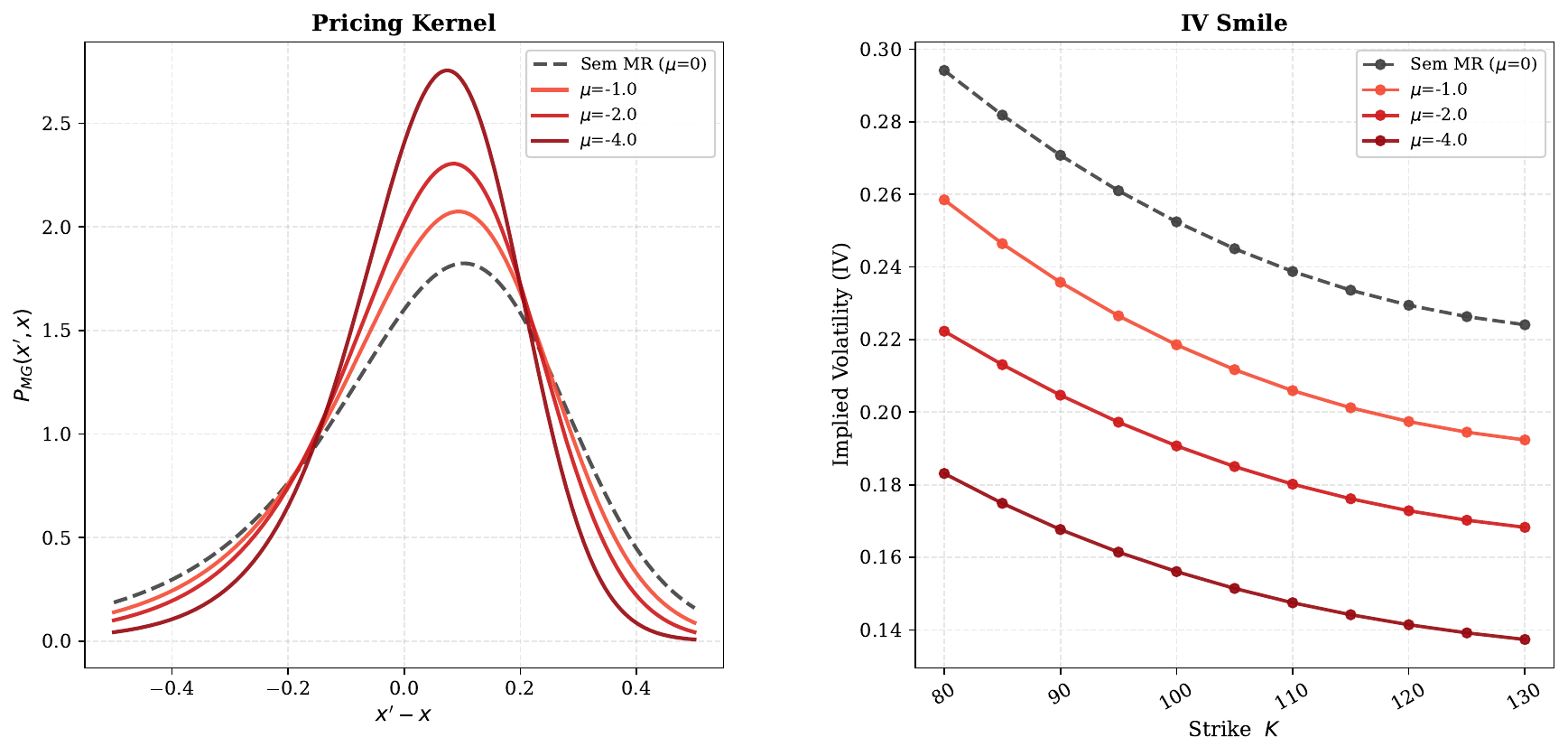}
    \caption{Effect of $\mu$ on the pricing kernel and IV smile. More negative values of $\mu$ reduce the stationary variance level and modify the long-term volatility behaviour.}
    \label{fig:param_mu_sweep}
\end{figure}

The influence of mean reversion is illustrated in Figures~\ref{fig:param_lambda_sweep} and~\ref{fig:param_mu_sweep}. Increasing $\lambda$ raises the stationary variance level and consequently shifts the implied volatility surface upward. Conversely, decreasing $\mu$ reduces the stationary variance level and modifies the speed at which the variance process returns towards equilibrium, resulting in lower long-term implied volatilities.

\subsection{Skew and Asymmetric Effects}

\begin{figure}[htbp]
    \centering
    \includegraphics[width=\textwidth]{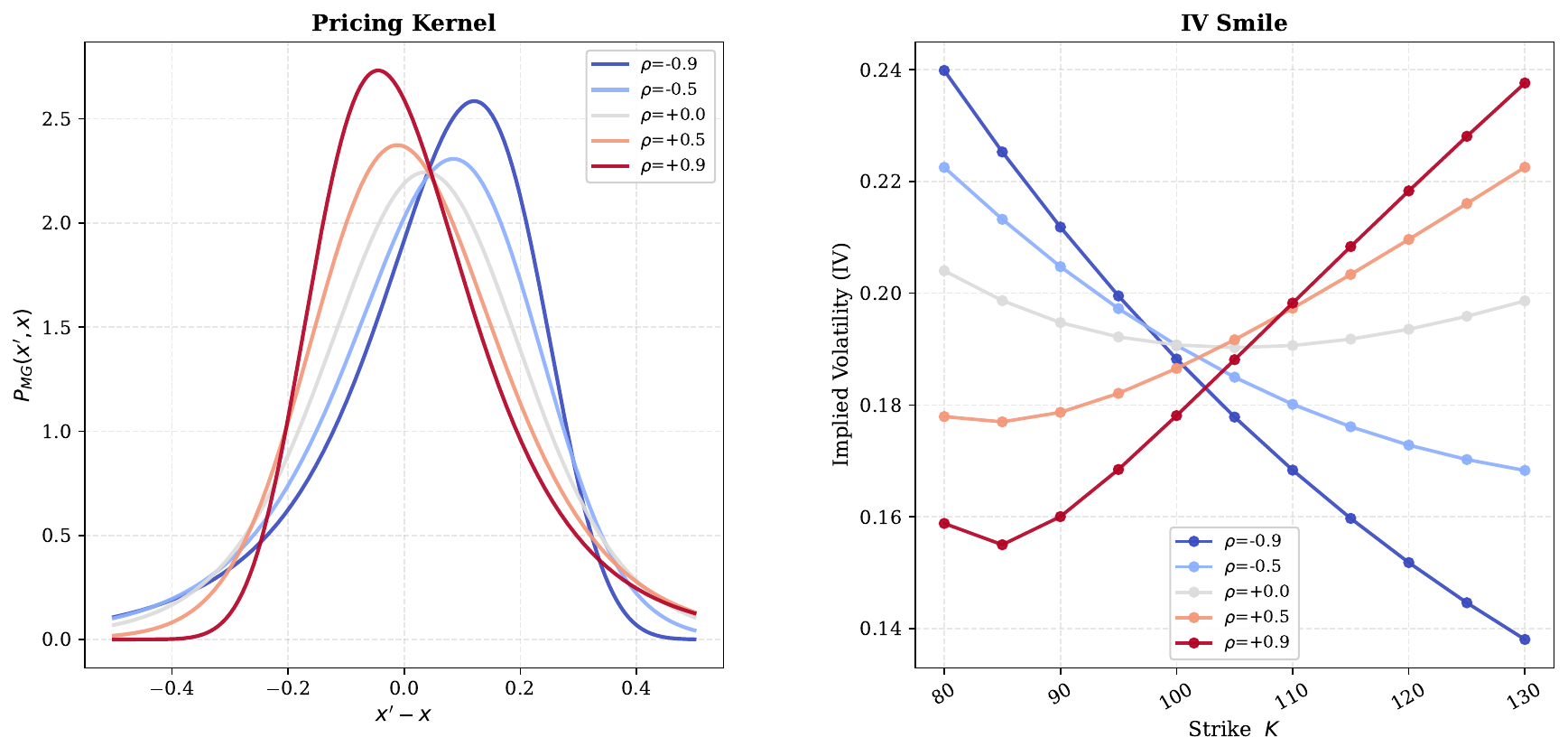}
    \caption{Impact of $\rho$ on the IV skew. Negative values generate a stronger negative skew due to the leverage effect.}
    \label{fig:param_rho}
\end{figure}

The correlation parameter $\rho$ is the main driver of the asymmetry of the implied volatility surface (Figure~\ref{fig:param_rho}). It controls the interaction between price and volatility shocks and therefore determines the direction and magnitude of the volatility skew.

Negative values of $\rho$ generate the leverage effect: downward movements of the underlying asset are associated with increases in volatility, producing a downward-sloping implied volatility smile and higher implied volatilities for out-of-the-money puts. Positive values reverse this asymmetry, whereas $\rho=0$ leads to a more symmetric volatility smile.

\subsection{Smile Curvature and Tail Behaviour}

The volatility-of-volatility parameter $\xi$ and the diffusion exponent $\alpha$ primarily control the curvature of the implied volatility smile and the behaviour of the return distribution tails.

\begin{figure}[htbp]
    \centering
    \includegraphics[width=\textwidth]{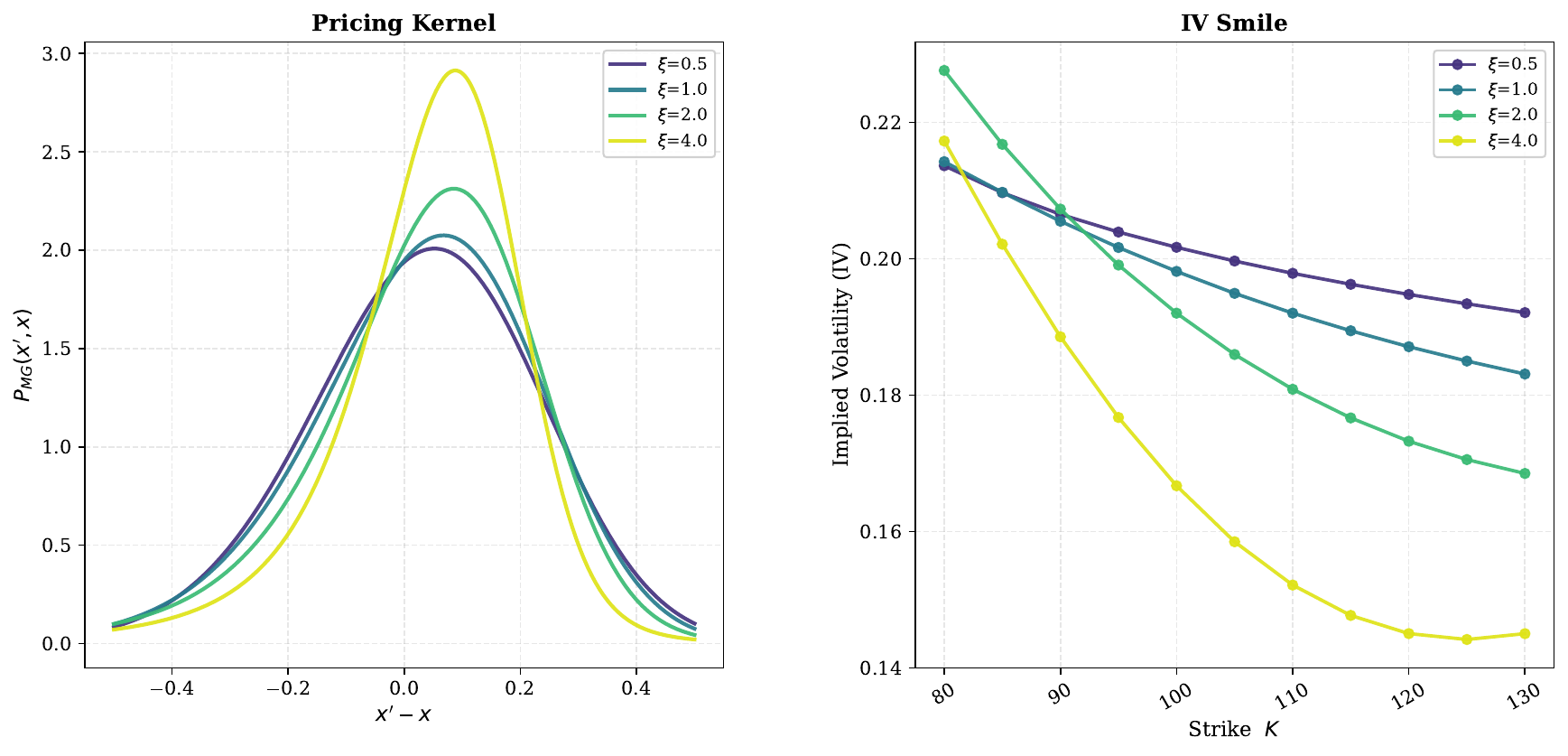}
    \caption{Effect of $\xi$ on the smile convexity. Increasing $\xi$ increases volatility fluctuations, producing heavier tails and stronger smile curvature.}
    \label{fig:param_xi}
\end{figure}

The parameter $\xi$ regulates the amplitude of volatility fluctuations (Figure~\ref{fig:param_xi}). Increasing $\xi$ increases the dispersion of variance paths, generating heavier tails and larger kurtosis. As a consequence, implied volatilities increase for deep out-of-the-money options, leading to a more pronounced smile.

\begin{figure}[htbp]
    \centering
    \includegraphics[width=\textwidth]{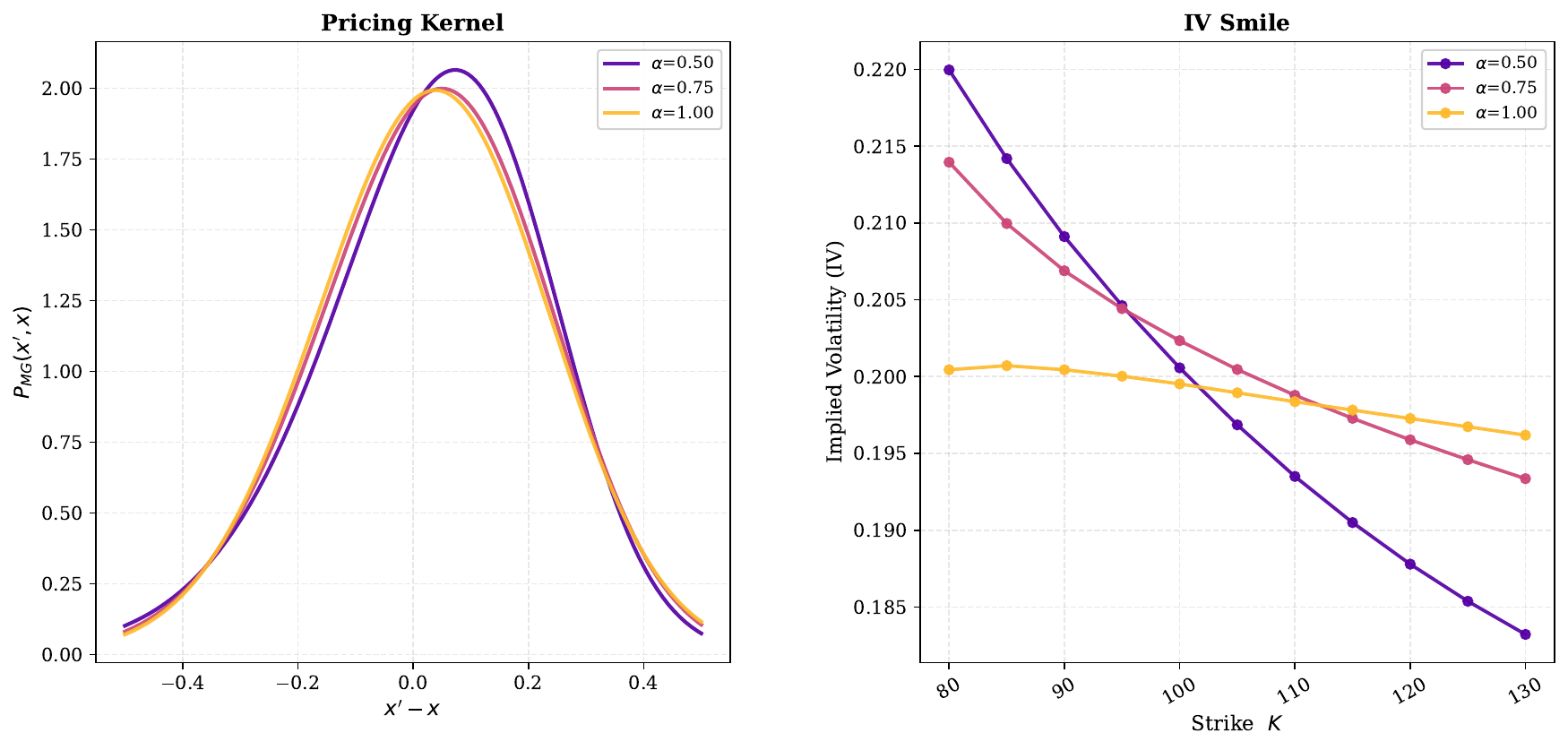}
    \caption{IV profiles for different values of $\alpha$ ($\xi=0.2$, reduced from the baseline to avoid boundary collapse for $\alpha<1$). Lower values increase the sensitivity of the volatility dynamics and amplify the implied volatility smile.}
    \label{fig:param_alpha}
\end{figure}

The exponent $\alpha$ determines the nonlinear dependence of volatility fluctuations on the variance state (Figure~\ref{fig:param_alpha}). Lower values of $\alpha$ increase the sensitivity of the variance dynamics to stochastic shocks and amplify the effect of $\xi$, producing stronger smile curvature. As $\alpha$ approaches unity, the variance dynamics become less sensitive to the current volatility level, reducing the dependence of the smile on volatility-of-volatility effects. For $\alpha<1$, the baseline $\xi=2.0$ produces near-explosive kernels, so this figure instead uses a reduced $\xi=0.2$ to keep the variance process numerically stable across all three values of $\alpha$.

The sensitivity analysis highlights the distinct roles of the Merton--Garman parameters. The parameters $\sigma_0$, $\lambda$, and $\mu$ mainly determine the volatility level and its maturity dependence; $\rho$ controls the skew through the price--volatility interaction; and $\xi$ and $\alpha$ regulate the curvature and tail behaviour of the implied volatility surface. This separation provides a clear interpretation of the model parameters and helps explain their different roles in calibration and numerical behaviour.

\section{Applying Machine Learning to Stochastic Volatility}\label{sec6}

Although the Propagator method is significantly faster than standard Monte Carlo (Section~\ref{memory}), calibration still requires thousands of repeated model evaluations per trading date, making direct optimization with the Propagator impractical. Neural surrogates for option pricing and model calibration were introduced by~\citet{hernandez2016calibration} and further developed by~\citet{liu2019pricing} and~\citet{horvath2021deep}. In this work, we train neural surrogates that replace each forward evaluation with a single network pass, enabling real-time calibration and instantaneous Greeks computation.

\subsection{Model Architecture and Training Setup}\label{subsec:ml_arch}

The networks map the 8-dimensional input $(\rho,\xi,\mu,\lambda,r,\sigma_0,K/S_0,T)$ to market observables. The exponent $\alpha$ is held fixed per model to avoid discontinuities in the input distribution that arise from mixing samples generated under fundamentally different diffusion regimes; separate models are trained for $\alpha\in\{0.50,0.75,1.00\}$.

\paragraph{Networks.} Two networks are trained: \textit{PricerNet} predicts $\log(C/S_0)$ and \textit{IVNet} predicts $\log(\mathrm{IV})$, both using SiLU activations~\citep{elfwing2018}. Two architectures are implemented in parallel: a \textbf{ResNet}~\citep{he2016} (256-unit projection followed by 4 residual blocks) and a \textbf{Mixture-of-Experts} (MoE)~\citep{jacobs1991} (4 sub-networks, $128{\to}128{\to}64$ units, with a 2-layer gating network). At inference, their outputs are \textbf{ensembled} by averaging~\citep{dietterich2000}, reducing approximation variance without additional training complexity.

\paragraph{Data.} 150,000 samples per $\alpha$ are generated with the C++ Propagator (Section~\ref{memory}). Strike coverage uses a V-shape Latin Hypercube Sampling (LHS) transformation~\citep{mckay1979} to concentrate points at the smile wings; maturities are sampled log-uniformly within four bins covering up to one year (approximately $[0,1\mathrm{M}]$, $[1\mathrm{M},3\mathrm{M}]$, $[3\mathrm{M},6\mathrm{M}]$, $[6\mathrm{M},1\mathrm{Y}]$). Each label uses 10,000 Monte Carlo paths.

\paragraph{Training.} \textit{IVNet} minimises RMSPE with a tail weight $W_{\rm extreme}=1.5$ for $m\notin[0.93,1.07]$. Sobolev regularization~\citep{czarnecki2017} and calendar-spread penalties are not used. A posteriori, the maturity--bias correlation is near zero ($<0.1$ across all $\alpha$; Section~\ref{subsec:Diagnostics}), although this diagnostic does not by itself rule out calendar-spread arbitrage. \textit{PricerNet} adds a convexity penalty $\mathrm{ReLU}(-\partial^2\hat{C}/\partial K^2)$ to its MSE loss to discourage butterfly arbitrage (by degree-1 homogeneity, $\partial^2 C/\partial K^2\ge0$ is equivalent to $\Gamma\ge0$). Both models use AdamW~\citep{loshchilov2017} with cosine annealing~\citep{loshchilov2016}.

\paragraph{Automatic Greeks.} The differentiable computational graph enables exact first- and second-order sensitivities via automatic differentiation~\citep{goodfellow2016}, with no finite differences required. Since the network parameterises the option price via moneyness $m=K/S_0$ rather than $(S_0,K)$ separately, $\Delta$ cannot be obtained by direct differentiation with respect to $S_0$. Instead, it is recovered via the degree-1 homogeneity of option prices in $(S_0,K)$~\citep{merton1973theory,wilmott1995mathfin}
\begin{equation}
\Delta = g - m\,\frac{\partial g}{\partial m},
\end{equation}
which is algebraically equivalent to $\partial C/\partial S$, and $\Gamma$ follows as
\begin{equation}
\Gamma = \frac{m^2}{S_0}\,\frac{\partial^2 g}{\partial m^2},
\end{equation}
where $g(m,\cdot)=C/S_0$ is the normalised price, i.e.\ the exponential of the PricerNet output. Since $T$ and $\sigma_0$ are explicit inputs to the network, Theta and Vega require no change of variables and follow directly as
\begin{equation}
\Theta = -S_0\,\frac{\partial g}{\partial T}, \qquad \mathcal{V} = S_0\,\frac{\partial g}{\partial \sigma_0}.
\end{equation}
First-order sensitivities are obtained from one backward pass via \texttt{torch.autograd.grad}, and $\Gamma$ from a second (double) backward pass, without any perturbation of inputs.

\subsection{Numerical Results and Performance Analysis}
\label{sec:Results}

We evaluate both networks on a held-out test set of ${\approx}76{,}000$ samples ($29{,}121$ / $18{,}362$ / $28{,}781$ for $\alpha=0.50/0.75/1.00$) across three diffusion regimes, focusing on pricing accuracy, internal consistency, and robustness under stress.

\subsubsection{Accuracy and Internal Consistency}
\label{subsec:PerfSummary}

Table~\ref{tab:perf_metrics} reports Mean Absolute Relative Error (MARE) by maturity and regime. For $\alpha=1.0$, price errors remain at or below $0.66\%$ throughout. The largest directional bias is $-0.71\%$, observed for $\alpha=0.75$ at maturities under one month. For $\alpha=0.75$, \textit{PricerNet} ($\mathrm{MARE}\approx4.80\%$, 3--6M) is notably less accurate than \textit{IVNet} ($3.24\%$) at intermediate horizons.

\begin{table}[ht]
\centering
\caption{Global performance metrics: Mean MARE for IVNet and PricerNet, and global convexity violation rates.}
\label{tab:perf_metrics}
\begin{tabular}{llcccc}
\toprule
\textbf{Regime} & \textbf{Maturity} & \textbf{IV MARE} & \textbf{Price MARE} & \textbf{IV Bias} & \textbf{Conv.\ Viol.$^{\dagger}$}\\
\midrule
\multirow{4}{*}{$\alpha=1.0$}
  & $<$1M  & 1.65\% & 0.66\% & $+0.14\%$ & \multirow{4}{*}{0.035\%}\\
  & 1--3M  & 0.79\% & 0.60\% & $+0.23\%$ & \\
  & 3--6M  & 0.63\% & 0.54\% & $+0.20\%$  & \\
  & $>$6M  & 0.64\% & 0.53\% & $+0.20\%$ & \\
\midrule
\multirow{4}{*}{$\alpha=0.5$}
  & $<$1M  & 2.07\% & 1.45\% & $-0.31\%$ & \multirow{4}{*}{0.069\%}\\
  & 1--3M  & 1.05\% & 1.13\% & $-0.14\%$ & \\
  & 3--6M  & 0.83\% & 0.80\% & $+0.05\%$ & \\
  & $>$6M  & 0.88\% & 0.74\% & $+0.13\%$ & \\
\midrule
\multirow{4}{*}{$\alpha=0.75$}
  & $<$1M  & 4.32\% & 4.32\% & $-0.71\%$ & \multirow{4}{*}{4.449\%}\\
  & 1--3M  & 3.41\% & 4.05\% & $-0.63\%$ & \\
  & 3--6M  & 3.24\% & 4.80\% & $-0.58\%$ & \\
  & $>$6M  & 2.86\% & 3.92\% & $-0.18\%$ & \\
\bottomrule
\multicolumn{6}{l}{\footnotesize$^{\dagger}$Averages across 30 LHS configurations.}
\end{tabular}
\end{table}

Internal consistency is assessed by inverting \textit{PricerNet} prices via Black--Scholes bisection and comparing with \textit{IVNet} ($\mathrm{MARE}_{\rm cross}$) on a random sample of the held-out test set. Results confirm near-perfect alignment for $\alpha=1.0$ ($0.462\%$), similarly strong alignment for $\alpha=0.5$ ($0.596\%$), and weaker alignment for $\alpha=0.75$ ($3.193\%$, max deviation $937.53\%$). Across this random test-set sample, large deviations are concentrated at short maturities ($<1\mathrm{M}$: mean $6.29\%$, up to $937.53\%$, vs.\ $2.3$--$3.6\%$ for longer tenors), consistent with near-zero vega in deep OTM, short-maturity contracts where $\mathcal{V}\approx0$. This is a distinct phenomenon from the long-maturity degeneracy discussed under Tail stress below, which is driven by extreme mean reversion rather than short time-to-expiry.

\subsubsection{Bias, Convexity, and Tail Stress}
\label{subsec:Diagnostics}

\begin{figure}[H]
    \centering
    \includegraphics[width=0.85\textwidth]{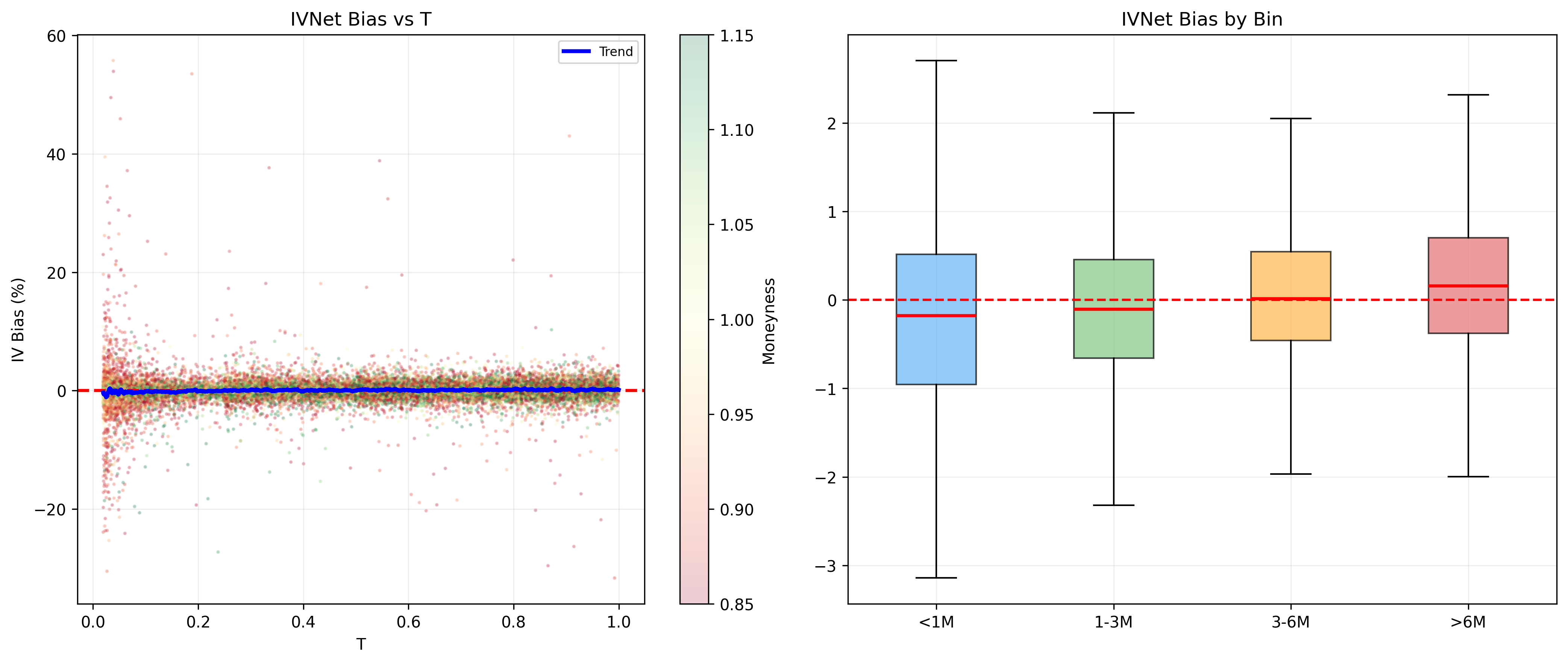}\\
    \centerline{\small(a) $\alpha=0.5$: $\mathrm{Corr}(T,\mathrm{bias})=+0.0603$}
    \vspace{0.4cm}
    \includegraphics[width=0.85\textwidth]{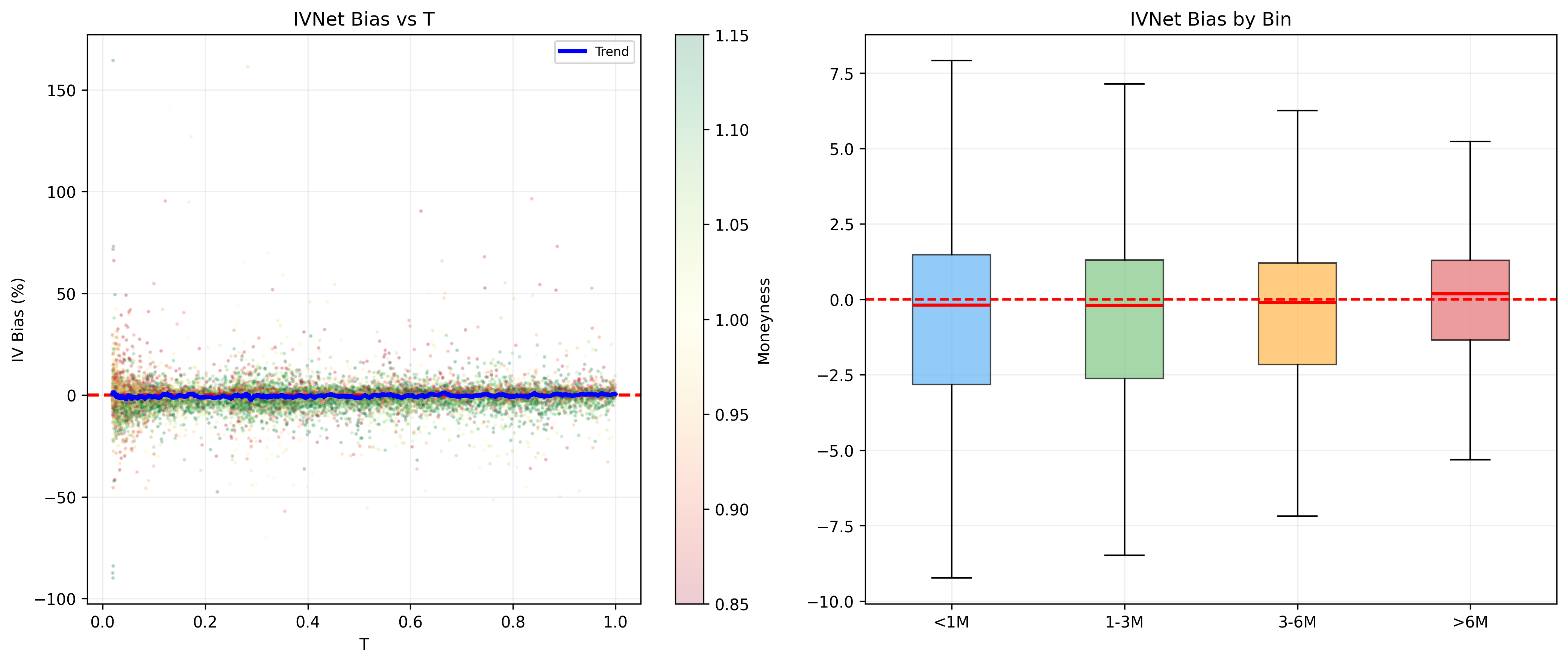}\\
    \centerline{\small(b) $\alpha=0.75$: $\mathrm{Corr}(T,\mathrm{bias})=+0.0354$}
    \vspace{0.4cm}
    \includegraphics[width=0.85\textwidth]{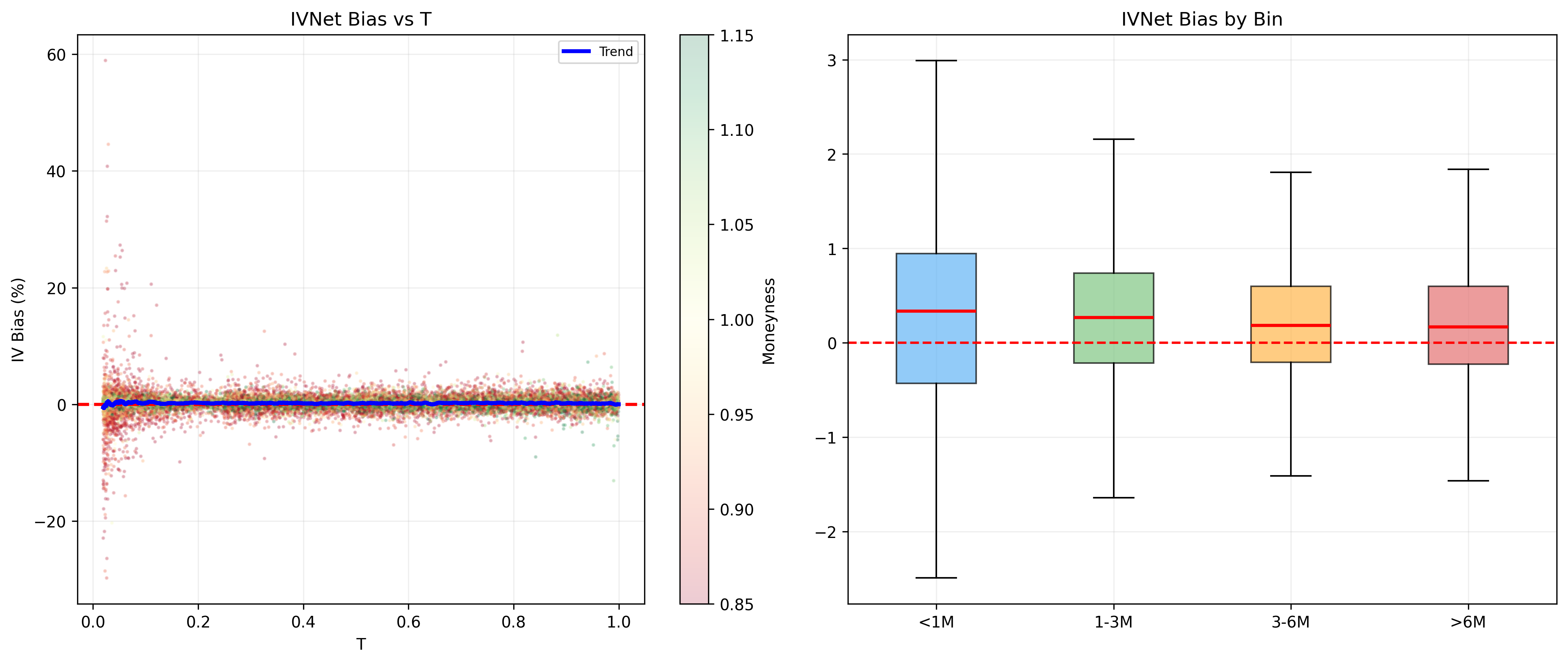}\\
    \centerline{\small(c) $\alpha=1.0$: $\mathrm{Corr}(T,\mathrm{bias})=+0.0021$}
    \caption{IVNet bias diagnostics. Near-horizontal trend lines and symmetric boxplots confirm term-structure neutrality across all diffusion regimes.}
    \label{fig:bias_diag_all}
\end{figure}

\paragraph{Bias neutrality.} To test for systematic maturity dependence without the sampling density of the training bins (Section~\ref{subsec:ml_arch}) biasing the correlation estimate, we generate a separate diagnostic sample with $T\sim\mathrm{Uniform}(0,1)$ years, and compute $\mathrm{Corr}(T,\mathrm{bias})$, the Pearson correlation coefficient between each contract's time-to-maturity $T$ and its signed relative prediction error, $\mathrm{bias}=(\hat y - y)/y$, where $y$ denotes the true price (for PricerNet) or true implied volatility (for IVNet) and $\hat y$ the corresponding network prediction. Given the large sample size, a classical significance test would reject zero correlation even for negligible values; we therefore assess maturity neutrality by the magnitude of $\mathrm{Corr}(T,\mathrm{bias})$ itself, following standard effect-size conventions~\citep{cohen1988statistical}, rather than by statistical significance. The correlation is near zero for \textit{PricerNet} ($|\mathrm{Corr}|<0.032$ across all $\alpha$) and at most $0.06$ for \textit{IVNet} (Figure~\ref{fig:bias_diag_all}), confirming term-structure neutrality across the full maturity range.

\paragraph{Convexity.} Table~\ref{tab:convexity} shows near-zero global violations for $\alpha\in\{0.5,1.0\}$ ($0.069\%$ and $0.035\%$, respectively), confirming the convexity penalty is highly effective where the surface is smooth. The elevated rate for $\alpha=0.75$ ($4.449\%$) is concentrated in a degenerate stress corner ($\rho\to-1$, $\lambda\ll1$, $\mu\ll0$) where the risk-neutral density concentrates sharply in the left tail, producing local curvature the soft penalty cannot fully suppress. This corner is not far from the empirically calibrated region for $\alpha=0.75$ specifically: across its 64 SPX calibration runs, $\rho<-0.80$ in $42.2\%$ of cases (mean $\rho=-0.795$) and $\lambda<0.30$ in $100\%$ of cases (mean $\lambda=0.178$), i.e.\ roughly two in five daily calibrations sit close to the degenerate corner. Consequently, the convexity guarantee for $\alpha=0.75$ is not a general property of the trained model, and should not be assumed to hold uniformly across all calibration settings; we return to this point in Section~\ref{subsec:calib_results}, where its implications for different calibration objectives are discussed in detail.

\begin{table}[ht]
  \centering
  \caption{PricerNet convexity violation rates on the held-out test set.}
  \label{tab:convexity}
  \begin{tabular}{lcc}
  \toprule
  Regime & Test obs. & Global \\
  \midrule
  $\alpha=0.5$  & 29{,}121 & $0.069\%$ \\
  $\alpha=0.75$ & 18{,}362 & $4.449\%$ \\
  $\alpha=1.0$  & 28{,}781 & $0.035\%$ \\
  \bottomrule
  \end{tabular}
\end{table}

\paragraph{Tail stress.} Using 30 LHS stress configurations evaluated at four maturities ($T\in\{1\mathrm{M},3\mathrm{M},6\mathrm{M},1\mathrm{Y}\}$), Table~\ref{tab:c08} reports errors at the primary failure corner ($\rho=-0.912$, $\mu=-3.16$; $\lambda=0.690$ for $\alpha=0.5$, $\lambda=0.150$ for $\alpha\in\{0.75,1.0\}$). \textit{IVNet} errors are large at this corner but remain below $20\%$ in all cases except $\alpha=0.75$ at $T=1\mathrm{Y}$ ($111.5\%$), where the model smile collapses under extreme mean reversion, amplifying relative errors at the far wings. The catastrophic \textit{PricerNet} MARE values do not reflect large absolute price errors --- they arise from near-zero vega amplification during Black--Scholes inversion, a geometric degeneracy independent of diffusion regime, concentrated at $T=1\mathrm{M}$ for $\alpha\in\{0.5,1.0\}$ and at $T=1\mathrm{Y}$ for $\alpha=0.75$. Outside this corner, both networks perform within acceptable bounds across all maturities and regimes.

\begin{table}[ht]
  \centering
  \caption{MARE (\%) at the stress corner ($\rho=-0.912$, $\mu=-3.16$) across all regimes and maturities.}
  \label{tab:c08}
  \footnotesize
  \begin{tabular}{lcccccccc}
  \toprule
   & \multicolumn{4}{c}{IVNet} & \multicolumn{4}{c}{PricerNet$^{\ddagger}$} \\
  \cmidrule(lr){2-5} \cmidrule(lr){6-9}
  $\alpha$ & 1M & 3M & 6M & 1Y & 1M & 3M & 6M & 1Y \\
  \midrule
  0.50 & 11.13 & 3.83 & 2.41 & 3.90 & 2{,}479{,}855.51 & 2.01 & 1.71 & 3.74 \\
  0.75 & 16.16 & 18.46 & 6.73 & 111.47 & 14.05 & 24.71 & 14.12 & 17{,}717.66 \\
  1.00 & 12.37 & 3.62 & 1.82 & 0.91 & 4{,}031{,}937.29 & 3{,}623.93 & 21.53 & 1.87 \\
  \bottomrule
  \multicolumn{9}{l}{\footnotesize$^{\ddagger}$PricerNet values via BS inversion; large numbers reflect near-zero vega, not price error.}
  \end{tabular}
  \end{table}

\section{Market Calibration}
\label{sec7}

This section evaluates the practical applicability of the proposed neural surrogate by calibrating the Merton--Garman model to observed SPX option markets. The trained networks replace repeated evaluations of the Propagator pricing engine during optimization, enabling large-scale calibration across multiple market days, elasticity specifications, and application-dependent objectives.

The calibration experiment uses end-of-day S\&P~500 (SPX) option chains over 16 trading days (16 April--16 May 2026), resulting in 192 independent calibrations corresponding to three elasticity specifications, $\alpha\in\{0.50,0.75,1.00\}$, and four alternative loss functions.

\subsection{Market Data Acquisition and Pre-processing}

The calibration dataset consists of end-of-day option chains on the S\&P 500 (SPX) index retrieved via the Yahoo Finance API~\citep{yahoo2026}.
 SPX options were selected for their deep liquidity and European-style exercise, which are consistent with the risk-neutral pricing framework underlying the propagator model.

Risk-free rates are sourced from the daily U.S. Treasury Yield Curve~\citep{treasury2026}, covering maturities of 1M, 1.5M, 2M, 3M, 4M, 6M, and 1Y. Since option expirations rarely coincide exactly with these tenors, the rate assigned to each contract is obtained by linear interpolation across the curve. 
The continuous dividend yield $q$ is estimated from European put--call parity,
\begin{equation}
    C - P = S_0\,e^{-qT} - K\,e^{-rT},
    \label{eq:pcp}
\end{equation}
solved at the eight strikes closest to ATM with valid two-sided quotes. The adopted value is the median of the resulting estimates, discarding values outside $(0\%, 10\%)$; a fallback of $q = 1.3\%$, reflecting the historical average dividend yield of the index~\citep{spindices2026}, is applied when no valid put--call pair is available. Implied volatility (IV) is then recovered for each contract by numerical inversion of the Black--Scholes formula on the mid-price $(bid + ask)/2$, within the search interval $\sigma \in [1\%, 1000\%]$.

The raw chain is subsequently filtered in four stages to ensure numerical stability and consistency with calibration objectives~\citep{christoffersen2004}. First, contracts must have a strictly positive bid and a relative bid-ask spread below 50\%. Second, options with a mid-price below \$0.50 or an implied volatility outside $[1\%, 500\%]$ are discarded. Third, the sample is restricted to out-of-the-money (OTM) contracts --- puts with $m = K/S_0 < 1$ and calls with $m \geq 1$ --- as ITM options carry redundant information under put--call parity and tend to exhibit wider spreads and lower liquidity. Fourth, an IQR filter is applied to $\log(\mathrm{IV})$ within each (date, maturity) bin, removing observations beyond $1.5 \times \mathrm{IQR}$ from the local distribution.

Finally, to prevent the optimiser from over-fitting maturities with high strike density, a single expiration is selected per reference tenor (1M, 1.5M, 2M, 3M, 4M, 6M, and 1Y). The algorithm chooses the expiry closest to the target maturity, subject to a maximum deviation of $\pm 15$ calendar days ($\approx0.041$ years). This term-structure balancing ensures that each maturity contributes equally to the calibration regardless of the number of listed strikes.

\subsection{Calibration Methodology}

The calibration procedure consists of two stages. First, market observations are transformed into a consistent set of inputs through the estimation of quantities required for risk-neutral pricing, including interest rates, dividend yields, and implied volatilities. Second, the model parameters are estimated by minimizing application-specific discrepancies between the observed and model-implied volatility surfaces.

The following subsections describe the calibration framework, the definition of the calibration objectives, and the optimization procedure used to identify the parameter set.

\subsubsection{Calibration Framework and Loss Functions}
\label{Calibration Framework and Loss Functions}

Calibration consists of identifying the model parameters that best reproduce the observed implied-volatility surface. The trained neural network acts as a surrogate forward model, mapping model parameters directly to implied volatilities and making repeated evaluations computationally feasible during optimization.

Following~\citet{christoffersen2004}, the calibration objective should reflect the intended application of the model, since a surface optimized for one purpose may perform poorly when assessed under another. Accordingly, four application-specific loss functions are considered. All objectives are defined in implied-volatility space rather than price space, following common practice in volatility-surface calibration, because implied volatility provides a scale-normalized representation of option values across strikes and maturities.

\subsubsection{Calibration Objectives} \label{subsec:calibration objectives}

The choice of calibration objective determines which regions of the implied-volatility surface are prioritized during optimization. Since different market participants assign different importance to strikes, maturities, and smile regions, four application-specific loss functions are considered. The Market Maker (MM) objective provides a balanced calibration across the full surface, while the Risk Manager (RM), Structurer (STR), and Exotics Desk (EXO) objectives introduce progressively more targeted preferences related to directional exposure, tail accuracy, and surface regularity.

\textbf{1. Market Maker (MM)}: A market maker must quote a consistent surface across the entire option chain --- puts, calls, short maturities, and long maturities alike. No single region should be systematically mispriced. To prevent tenors with more available strikes from dominating the fit, the loss is computed as the average across tenors of the per-tenor Mean Absolute Relative Error (MARE) in IV:
\begin{equation}
    \mathcal{L}_{\mathrm{MM}} = \frac{1}{|\mathcal{T}|} \sum_{\tau \in \mathcal{T}} \frac{1}{|\mathcal{K}_\tau|} \sum_{i \in \mathcal{K}_\tau} \left| \frac{\sigma_i^{\mathrm{mkt}} - \sigma_i^{\mathrm{mdl}}}{\sigma_i^{\mathrm{mkt}}} \right|,
\end{equation}
where $\mathcal{T}$ is the set of target tenors and $\mathcal{K}_\tau$ is the set of OTM options at tenor $\tau$. This objective provides the most balanced calibration profile and serves as the natural benchmark.

\textbf{2. Risk Manager (RM)}: A buy-side risk manager is primarily concerned with hedging a long equity portfolio. The relevant exposure is to upside moves, as the portfolio is already long the underlying; therefore, the key quantity is the behaviour of the implied-volatility surface on the call wing. The calibration focuses exclusively on OTM calls ($m>1$), using the same per-tenor MARE structure:
\begin{equation}
    \mathcal{L}_{\mathrm{RM}} = \frac{1}{|\mathcal{T}|} \sum_{\tau \in \mathcal{T}} \frac{1}{|\mathcal{K}_\tau^{+}|} \sum_{i \in \mathcal{K}_\tau^{+}} \left| \frac{\sigma_i^{\mathrm{mkt}} - \sigma_i^{\mathrm{mdl}}}{\sigma_i^{\mathrm{mkt}}} \right|,
\end{equation}
where $\mathcal{K}_\tau^{+}$ contains only OTM calls. By excluding puts from the objective, the calibration can prioritize the right wing of the smile.

\textbf{3. Structurer (STR)}: A structurer designs products whose payoffs are concentrated at specific OTM call strikes. Errors at deep OTM strikes may therefore have a larger impact on product valuation than errors close to the money. To reflect this, a moneyness-dependent weight is applied, increasing approximately linearly from $1\times$ at the money to $5\times$ at $m=1.15$:
\begin{equation}
    w(m) =
    \begin{cases}
    1 + 4 \dfrac{\ln m}{\ln 1.15}, & m > 1,\\
    1, & m \leq 1.
    \end{cases}
\end{equation}

The corresponding loss is
\begin{equation}
    \mathcal{L}_{\mathrm{STR}} =
    \frac{1}{N}\sum_{i=1}^{N}
    w(m_i)
    \left|
    \frac{\sigma_i^{\mathrm{mkt}}-\sigma_i^{\mathrm{mdl}}}
    {\sigma_i^{\mathrm{mkt}}}
    \right|.
\end{equation}

Both puts and calls are included so that the calibrated surface remains globally consistent, while larger weights emphasize accuracy in the far call wing.

\textbf{4. Exotics Desk (EXO)}: An exotics desk is exposed to path-dependent payoffs that are sensitive to the curvature of the volatility surface. The EXO objective therefore augments the MM loss with a convexity penalty:
\begin{equation}
    \mathcal{L}_{\mathrm{EXO}}
    =
    \mathcal{L}_{\mathrm{MM}}
    +
    \gamma
    \sum_{\tau\in\mathcal{T}}
    \sum_j
    \max\left(
    0,
    -
    \frac{\partial^2\hat{\sigma}}
    {\partial m^2}
    \bigg|_{m_j,\tau}
    \right),
\end{equation}
where the second derivative is evaluated numerically on a fine moneyness grid and $\gamma=1.0$. The penalty activates when the implied-volatility smile becomes locally concave, discouraging irregular smiles. Local concavity of the implied-volatility smile is not by itself a static-arbitrage violation, since the no-butterfly condition concerns the convexity of call prices in strike.

\subsubsection{Optimization Procedure}

The calibration is performed in two stages. First, Differential Evolution~\citep{storn1997differential} is used as a global optimization method over the parameter space. Since the calibration objective is generally non-convex, a purely gradient-based method may converge to local minima. Differential Evolution avoids this limitation by maintaining a population of candidate solutions that explores the parameter space before convergence.

Once a promising region has been identified, L-BFGS-B~\citep{byrd1995} is applied as a local refinement step to obtain the final solution while enforcing the prescribed parameter bounds.

Throughout the optimization, the trained neural network acts as the surrogate forward model
\[
\Phi:\Theta\rightarrow\hat{\sigma},
\]
replacing each Propagator model evaluation with a single forward pass. Since Differential Evolution requires thousands of evaluations for each calibration date, this surrogate is what makes the full historical calibration study computationally feasible.

\subsection{Calibration Results and Discussion}
\label{subsec:calib_results}

The calibration is applied to a sample of 16 trading days spanning from April 16 to May 16, 2026, yielding 192 calibration runs in total. Performance is evaluated using the Mean Absolute Relative Error (MARE) computed on all observed puts and calls across seven tenors, serving as a neutral benchmark common to all four loss functions.

Table~\ref{tab:mare_summary} reports the mean diagnostic MARE averaged over the calibration dates. Several consistent patterns emerge across all elasticity specifications. MM achieves the lowest diagnostic MARE in every specification, reaching $1.56\%$ for $\alpha=1.00$. EXO matches MM in all three specifications, indicating that the convexity penalty is inactive for these calibrated surfaces. This should not be interpreted as a general property of the model: as discussed in Section~\ref{subsec:Diagnostics}, approximately two in five calibrations with $\alpha=0.75$ lie close to regions where the trained PricerNet exhibits non-trivial convexity violations (Table~\ref{tab:convexity}). The EXO penalty acts on the curvature of the implied-volatility smile rather than on the price convexity of PricerNet, so it does not by itself exclude such solutions. STR shows intermediate performance, essentially tying MM for $\alpha=0.75$ ($1.93\%$ both). RM consistently delivers the highest diagnostic MARE, as its call-only focus fails to identify critical left-tail parameters such as $\rho$ and $\xi$; the gap is largest for $\alpha=0.75$ ($4.95\%$ vs $1.93\%$ for MM, a factor of $2.6$), compared with $8.18\%$ vs $5.82\%$ for $\alpha=0.50$.

\begin{table}[htbp]
\centering
\caption{Mean diagnostic MARE (\%) by loss function and elasticity (16 April -- 16 May 2026).}
\label{tab:mare_summary}
\begin{tabular}{lcccc}
\toprule
 & \textbf{MM} & \textbf{RM} & \textbf{STR} & \textbf{EXO} \\
\midrule
$\alpha = 0.50$ & 5.82 & 8.18 & 6.16 & 5.82 \\
$\alpha = 0.75$ & 1.93 & 4.95 & 1.93 & 1.93 \\
$\alpha = 1.00$ & 1.56 & 2.67 & 1.77 & 1.56 \\
\bottomrule
\end{tabular}
\end{table}

Table~\ref{tab:mare_tenor_all} reveals how calibration accuracy varies across the term structure. For all elasticity specifications, errors tend to increase at longer maturities, reflecting the limited flexibility of a single-factor stochastic volatility model. This effect is particularly evident for $\alpha=1.00$, where the MM error increases from $1.20\%$ at 3M to $2.90\%$ at 1Y. In contrast, $\alpha=0.50$ exhibits relatively uniform errors across the intermediate maturities before deteriorating sharply at 1Y. The RM objective has the largest error at the 1M tenor for every $\alpha$, and at 1Y for $\alpha\in\{0.50,1.00\}$, confirming that calibrating only to the call wing sacrifices global accuracy.

\begin{table}[htbp]
\centering
\caption{Mean MARE (\%) by tenor, loss function, and elasticity parameter.}
\label{tab:mare_tenor_all}
\begin{tabular}{llccccccc}
\toprule
$\alpha$ & & \textbf{1M} & \textbf{1.5M} & \textbf{2M} & \textbf{3M} & \textbf{4M} & \textbf{6M} & \textbf{1Y} \\
\midrule
\multirow{4}{*}{$0.50$}
 & MM  & 6.42 & 5.53 & 5.40 & 5.23 & 5.39 & 6.43 & 7.92 \\
 & RM  & 8.66 & 7.88 & 7.08 & 7.00 & 8.27 & 8.58 & 15.05 \\
 & STR & 7.33 & 6.28 & 5.61 & 5.32 & 5.70 & 6.31 & 9.25 \\
 & EXO & 6.42 & 5.53 & 5.40 & 5.23 & 5.39 & 6.43 & 7.91 \\
\midrule
\multirow{4}{*}{$0.75$}
 & MM  & 2.19 & 2.16 & 1.98 & 1.75 & 1.36 & 1.23 & 3.61 \\
 & RM  & 5.78 & 5.67 & 4.83 & 4.68 & 4.96 & 4.17 & 4.11 \\
 & STR & 2.53 & 2.00 & 1.66 & 1.46 & 1.58 & 1.62 & 5.95 \\
 & EXO & 2.19 & 2.17 & 1.98 & 1.75 & 1.36 & 1.23 & 3.60 \\
\midrule
\multirow{4}{*}{$1.00$}
 & MM  & 1.74 & 1.47 & 1.33 & 1.20 & 1.38 & 1.99 & 2.90 \\
 & RM  & 3.52 & 1.87 & 1.45 & 2.20 & 3.15 & 3.92 & 3.89 \\
 & STR & 1.93 & 1.15 & \textbf{0.90} & 1.57 & 2.43 & 3.15 & 3.42 \\
 & EXO & 1.73 & 1.47 & 1.33 & 1.20 & 1.38 & 2.00 & 2.91 \\
\bottomrule
\end{tabular}
\end{table}

\begin{figure}[htbp]
    \centering

    \includegraphics[width=\textwidth]{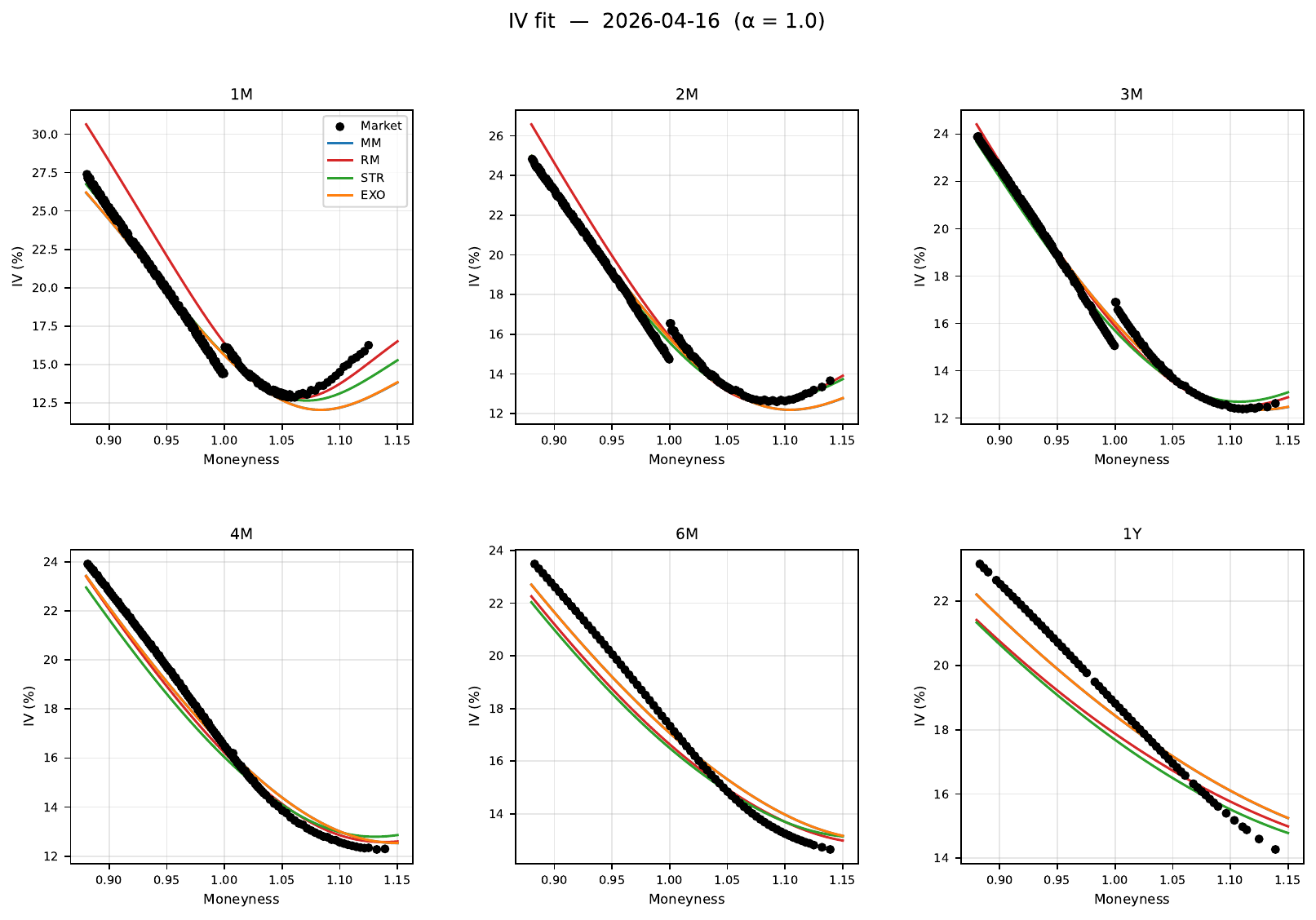}
    \caption{Fitted IV smiles across six tenors on April 16, 2026 ($\alpha = 1.00$, ensemble model). Calibrated parameters in table below.}
    \label{fig:iv_fit_divergent}
    \vspace{0.2cm}
    {\footnotesize
    \begin{tabular}{lrrrrr}
    \toprule
     & $\rho$ & $\xi$ & $\mu$ & $\lambda$ & $\sigma_0$ \\
    \midrule
    MM  & $-0.724$ & $5.750$ & $\approx 0$ & $0.149$ & $0.158$ \\
    RM  & $-0.712$ & $9.473$ & $\approx 0$ & $0.264$ & $0.191$ \\
    STR & $-0.674$ & $6.391$ & $\approx 0$ & $0.150$ & $0.162$ \\
    EXO & $-0.723$ & $5.777$ & $\approx 0$ & $0.150$ & $0.158$ \\
    \bottomrule
    \end{tabular}}
\end{figure}

Figure~\ref{fig:iv_fit_divergent} illustrates the IV fit across six reference tenors (1M, 2M, 3M, 4M, 6M and 1Y) on April~16,~2026, the most divergent date for $\alpha=1.00$ in the sample. The contrast between loss functions is most visible at the short end and beyond 4M: while MM, STR, and EXO track the observed put wing closely across all maturities, the RM calibration pushes $\xi$ close to its upper bound ($9.47$ of $10.0$) and $\lambda$ to $0.264$, nearly double the MM estimate of $0.149$, producing a systematically flatter smile that underfits the put skew at every tenor.

\begin{figure}[htbp]
    \centering
    \includegraphics[width=\textwidth]{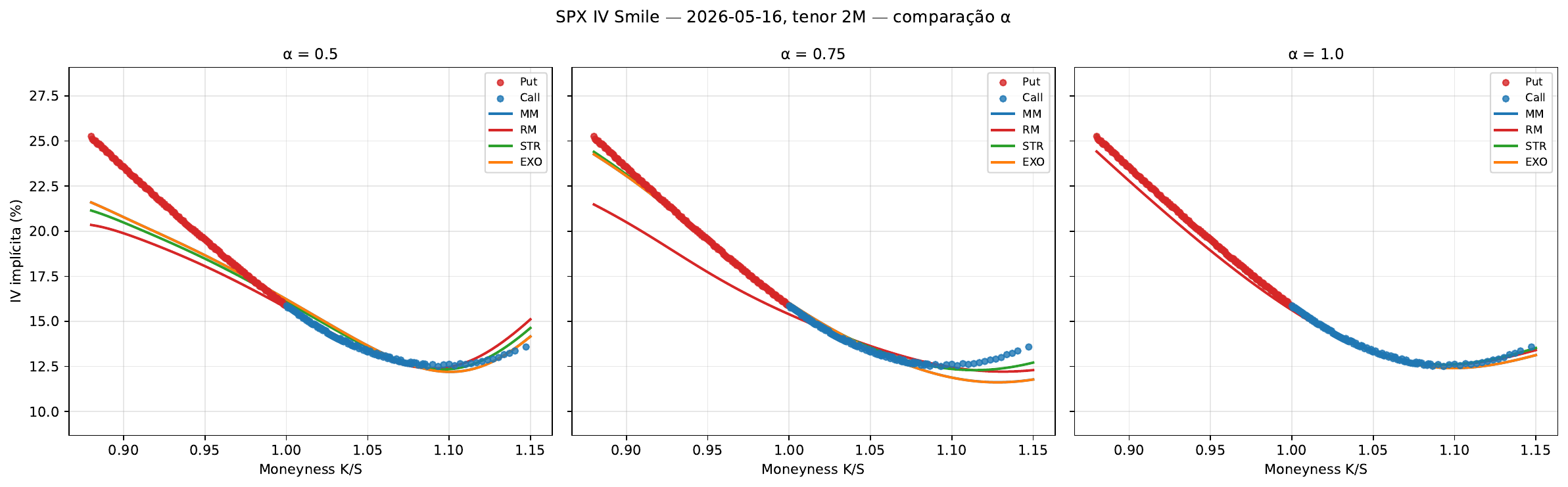}
    \caption{Fitted IV smiles on May 16, 2026, 2-month tenor, across three elasticity specifications. Red dots: OTM puts; blue dots: OTM calls. Parameters below.}
    \label{fig:iv_fit_best}
    \vspace{0.2cm}
    {\footnotesize
    \begin{tabular}{llrrrrr}
    \toprule
    $\alpha$ & Loss & $\rho$ & $\xi$ & $\mu$ & $\lambda$ & $\sigma_0$ \\
    \midrule
    \multirow{4}{*}{$0.50$}
     & MM  & $-0.990$ & $0.500$ & $-3.997$ & $0.197$ & $0.144$ \\
     & RM  & $-0.978$ & $0.500$ & $-4.000$ & $0.173$ & $0.145$ \\
     & STR & $-0.990$ & $0.500$ & $-3.999$ & $0.183$ & $0.147$ \\
     & EXO & $-0.990$ & $0.500$ & $-4.000$ & $0.197$ & $0.144$ \\
    \midrule
    \multirow{4}{*}{$0.75$}
     & MM  & $-0.801$ & $2.314$ & $-4.000$ & $0.219$ & $0.157$ \\
     & RM  & $-0.741$ & $1.634$ & $-3.999$ & $0.176$ & $0.143$ \\
     & STR & $-0.741$ & $2.491$ & $-3.866$ & $0.225$ & $0.155$ \\
     & EXO & $-0.801$ & $2.315$ & $-4.000$ & $0.219$ & $0.157$ \\
    \midrule
    \multirow{4}{*}{$1.00$}
     & MM  & $-0.709$ & $6.662$ & $\approx 0$ & $0.211$ & $0.149$ \\
     & RM  & $-0.670$ & $7.635$ & $-3.249$ & $0.298$ & $0.150$ \\
     & STR & $-0.691$ & $7.189$ & $\approx 0$ & $0.232$ & $0.148$ \\
     & EXO & $-0.709$ & $6.662$ & $\approx 0$ & $0.211$ & $0.149$ \\
    \bottomrule
    \end{tabular}}
\end{figure}

Figure~\ref{fig:iv_fit_best} shows the best-fit date (May~16,~2026, 2M tenor) across the three elasticity specifications. For $\alpha = 1.00$, MM, STR, and EXO are visually indistinguishable, while RM departs from the market mainly on the put wing, which it does not fit. For $\alpha=0.50$, all four losses drive $\xi$ to its lower bound ($0.500$) and $\mu$ toward its lower bound ($\approx-4.0$), the same bound-pinning observed on all calibration dates (see below). Under $\alpha = 0.75$, the four losses show greater dispersion than under $\alpha=1.00$, consistent with its higher diagnostic MARE (Table~\ref{tab:mare_summary}).

Overall, $\alpha=1.00$ provides the most consistent fit for the SPX index. For $\alpha=1.00$, $\mu$ converges to the edge of the admissible region, $\mu\approx0$, in 95\% of runs, so the calibration identifies no mean reversion and $V^*=-\lambda/\mu$ is not defined; for $\alpha=0.50$ the optimiser instead drives $\mu$ to its lower bound ($-4.0$) in 62\% of daily calibrations. However, for $\alpha=0.50$ this cannot be read in isolation as evidence of genuinely identified mean reversion: across the same 64 runs, $\xi$ sits at its lower box bound ($0.500$) in $100\%$ of calibrations (mean $0.500004$, essentially exact) and $\rho$ sits at its lower bound ($-0.99$) in $95.3\%$ of calibrations, with only 3 of the 16 dates showing $\rho$ move meaningfully away from $-0.99$ in any loss. $\mu$ is the only one of the three parameters that varies substantially day to day (ranging up to $-2.997$ on 2026-05-05); $\rho$ and $\xi$ are essentially always pinned. 

This behaviour suggests that the lower bound imposed on $\xi$ ($0.50$)  may be too restrictive for the $\alpha=0.50$ (CIR-like) specification when calibrated to SPX data, rather than indicating genuinely identified mean-reversion dynamics.
Accordingly, the observed variability in $\mu$ should be interpreted with this caveat, and revisiting the lower bound on $\xi$ for $\alpha=0.50$ appears warranted before drawing further conclusions from this specification.
 $\alpha=0.75$ shows a bimodal split in $\mu$ between the two regimes, without the same degree of $\rho$/$\xi$ bound-pinning seen at $\alpha=0.50$. 

Overall, the empirical results support the central argument of \citet{christoffersen2004} that calibration objectives should be tailored to the intended application. More broadly, they demonstrate that the proposed surrogate framework enables repeated market calibration under multiple objective functions while allowing the calibration process to be adapted efficiently to different practical applications.

\subsection{Option Greeks via Automatic Differentiation}
An additional advantage of the neural-network surrogate is that option sensitivities can be obtained directly through automatic differentiation. Rather than approximating derivatives by finite differences, the trained network provides exact derivatives of its own output with respect to the input variables, enabling efficient computation of the standard option Greeks.

Since European call prices are homogeneous of degree one in $(S_0,K)$~\citep{merton1973theory,wilmott1995mathfin}, writing $C=S_0\,g(m,\cdot)$ with $m=K/S_0$ and differentiating at fixed $K$ yields (Section~\ref{subsec:ml_arch})
\begin{equation}
    \Delta = g - m\,\frac{\partial g}{\partial m}, \qquad \Gamma = \frac{m^2}{S_0}\,\frac{\partial^2 g}{\partial m^2},
    \label{eq:delta_gamma}
\end{equation}
with $\Theta$ and $\mathrm{vega}$ following directly as
\begin{equation}
    \Theta = -S_0\,\frac{\partial g}{\partial T}, \qquad \mathcal{V} = S_0\,\frac{\partial g}{\partial \sigma_0}.
    \label{eq:theta_vega}
\end{equation}
All four sensitivities are computed through reverse-mode automatic differentiation using \texttt{torch.autograd.grad}. Unlike finite-difference approximations, this approach requires no perturbation of the input variables and yields machine-precision derivatives of the surrogate model at the cost of two backward passes (one for the first-order Greeks and one more for $\Gamma$).

\begin{figure}[htbp]
    \centering
    \includegraphics[width=\textwidth]{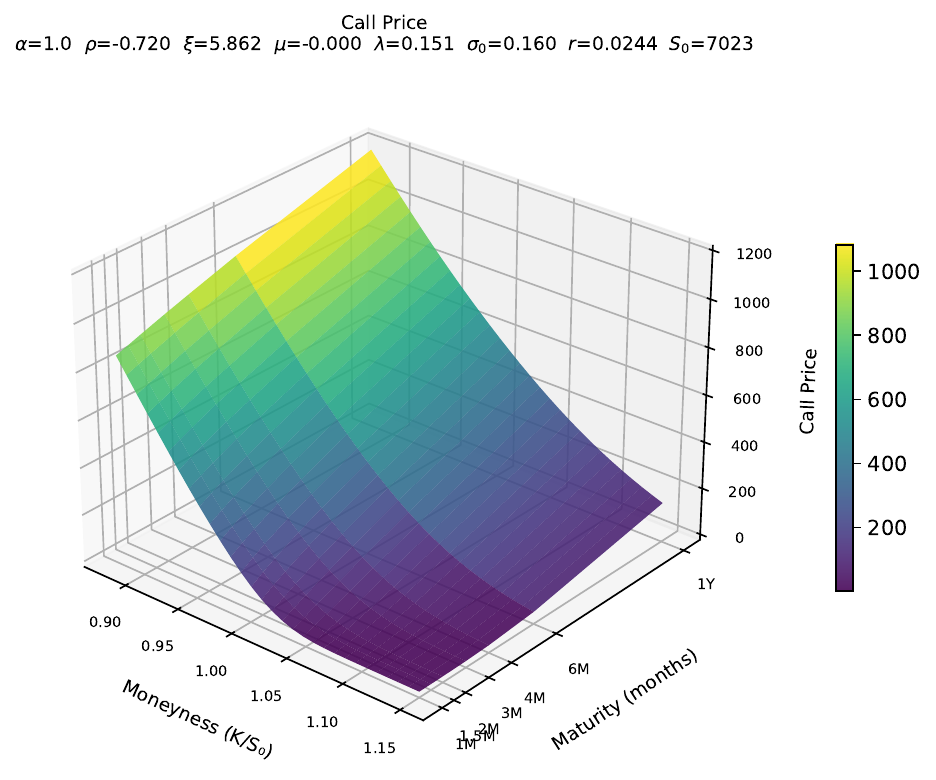}
    \caption{Call price surface computed from the MM-calibrated model ($\alpha=1.00$, 16 April 2026).}
    \label{fig:greek_price}
\end{figure}

\begin{figure}[htbp]
    \centering
    \begin{minipage}{0.48\textwidth}
        \centering
        \includegraphics[width=\linewidth]{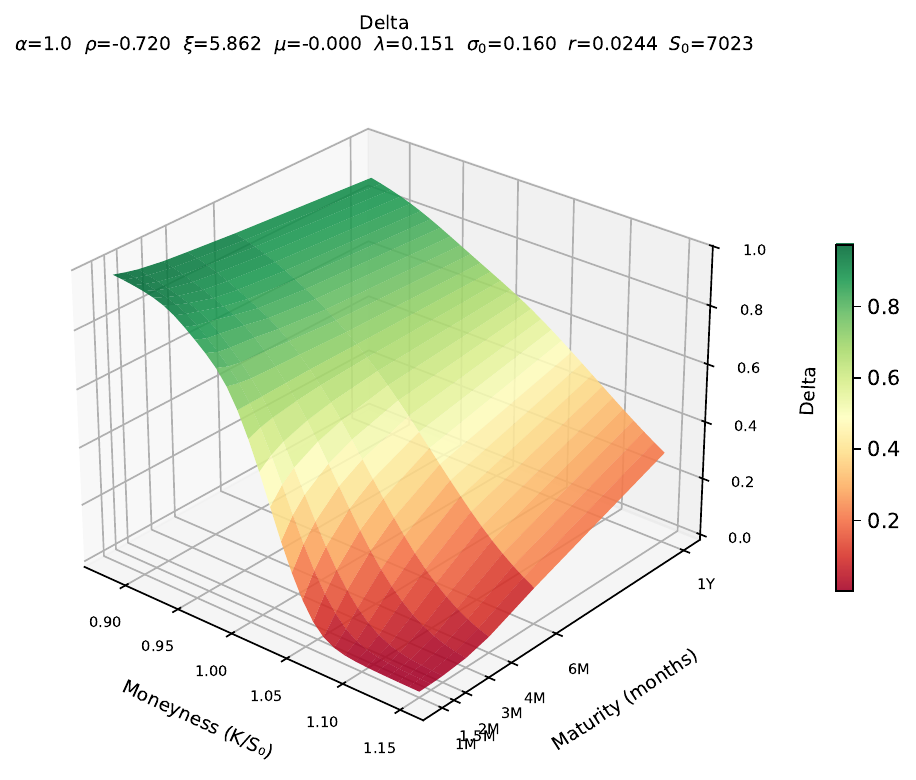}
        \caption{$\Delta$ surface. Values lie in $(0,1)$ and decrease monotonically with moneyness.}
        \label{fig:greek_delta}
    \end{minipage}\hfill
    \begin{minipage}{0.48\textwidth}
        \centering
        \includegraphics[width=\linewidth]{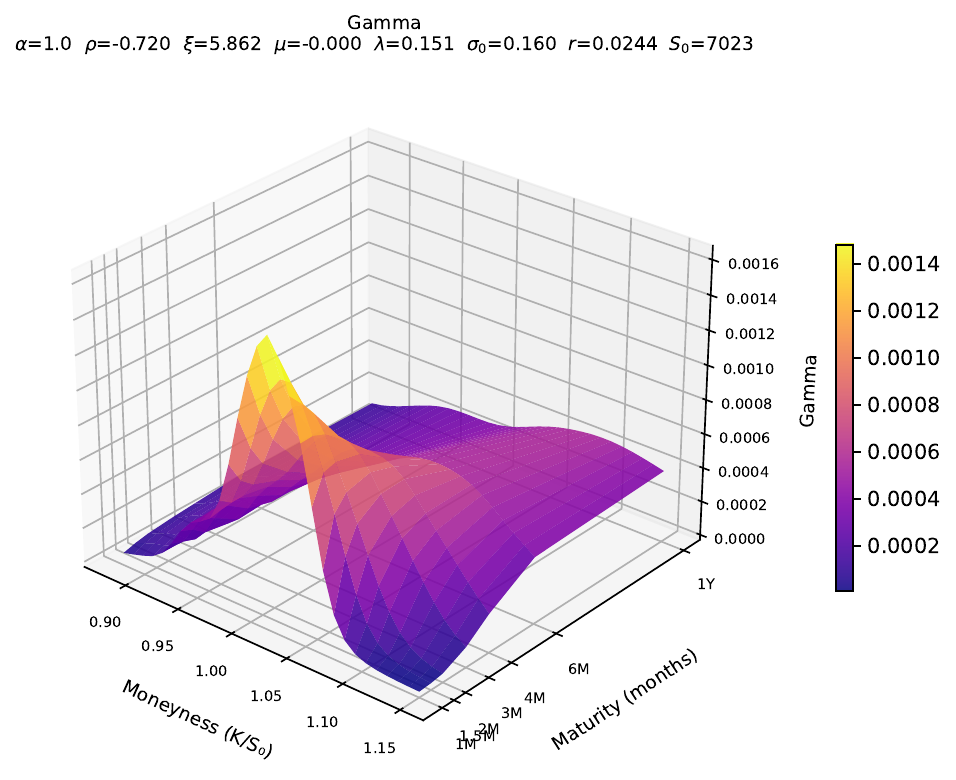}
        \caption{$\Gamma$ surface. Non-negative throughout, peaking
        near ATM at short maturities.}
        \label{fig:greek_gamma}
    \end{minipage}
    \label{fig:greek_price_delta}
\end{figure}

\begin{figure}[htbp]
    \centering
    \begin{minipage}{0.48\textwidth}
        \centering
        \includegraphics[width=\linewidth]{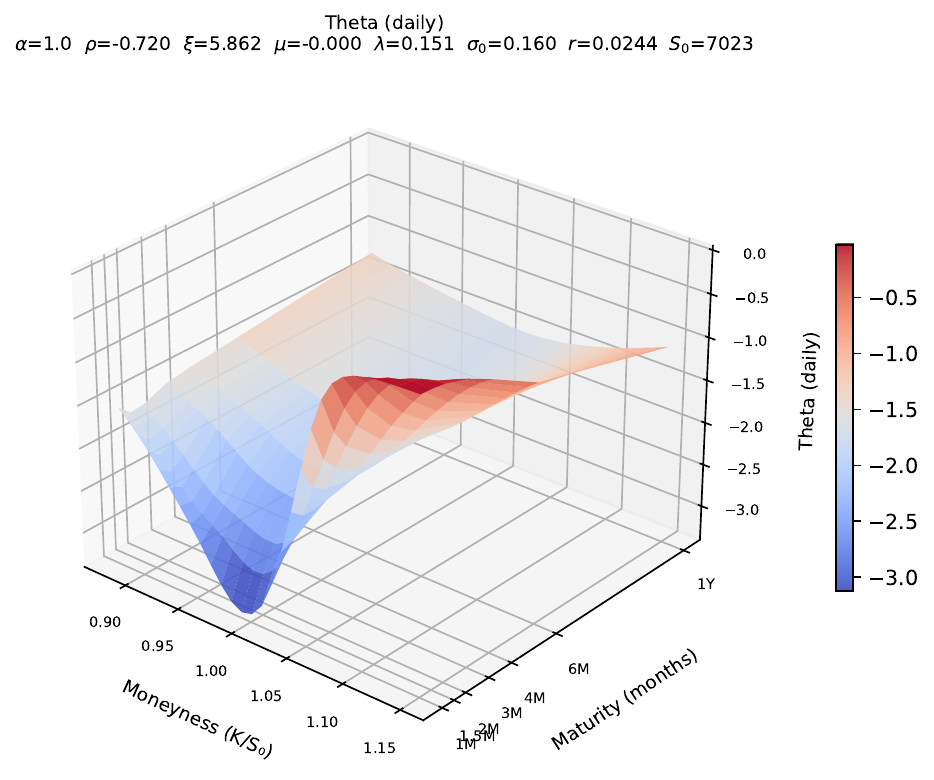}
        \caption{$\Theta$ surface (daily). Non-positive throughout,
        most negative near ATM at short tenor.}
        \label{fig:greek_theta}
    \end{minipage}\hfill
    \begin{minipage}{0.48\textwidth}
        \centering
        \includegraphics[width=\linewidth]{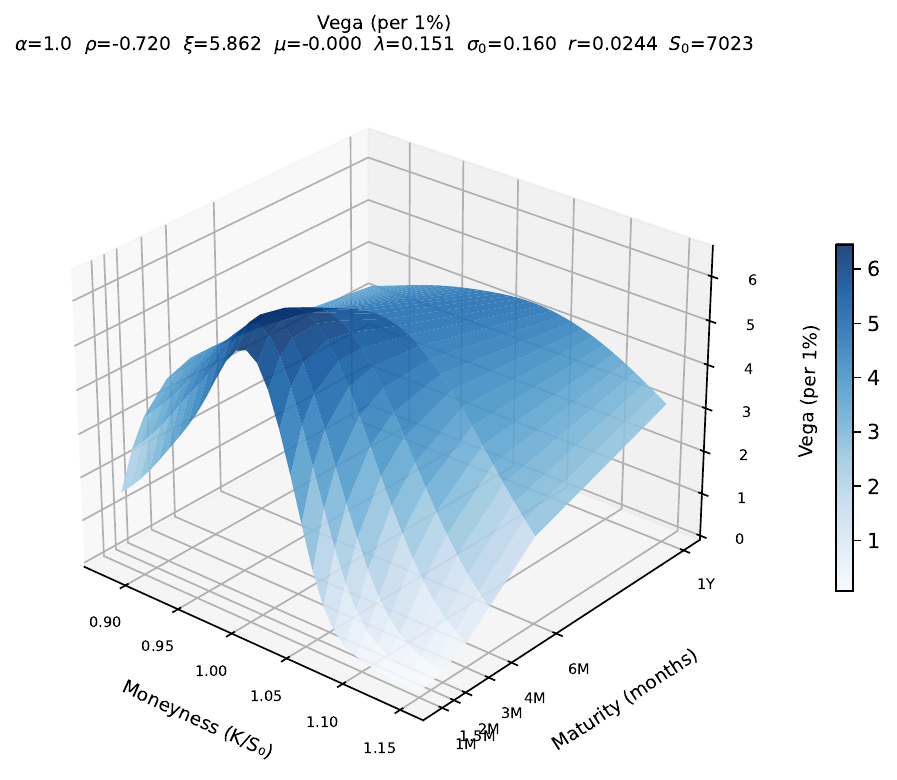}
        \caption{$\mathcal{V}$ surface (per $1\%$ change in
        $\sigma_0$). Peaks near ATM at intermediate maturities
        (3M--6M).}
        \label{fig:greek_vega}
    \end{minipage}
    \label{fig:greek_theta_vega}
\end{figure}

Figures~\ref{fig:greek_price}--\ref{fig:greek_vega} show the five surfaces computed from the MM-calibrated parameters for April~16,~2026 ($\alpha=1.00$, $S_0=7{,}022.95$, $\rho=-0.720$, $\xi=5.862$, $\lambda=0.151$, $\sigma_0=0.160$), over the moneyness grid $m\in[0.88,1.15]$ and the seven reference tenors. All surfaces are smooth and financially consistent: $\Delta\in(0,1)$ and monotonically decreasing in $m$; $\Gamma\geq0$ with a sharp ATM peak at short maturities; $\Theta\leq0$ throughout, most negative near ATM at short tenor; $\mathcal{V}\geq0$ peaking at near-ATM intermediate maturities (3M--6M), where stochastic volatility contributes most to option value.

These results demonstrate that the surrogate model provides not only accurate option prices but also smooth first- and second-order sensitivities, making it suitable for hedging and risk-management applications without requiring additional numerical differentiation.

\section{Conclusion}
\label{sec:conclusion}

This work implemented and validated a complete pipeline for pricing and calibrating European options under Merton--Garman stochastic volatility dynamics, building on the quantum-finance path-integral formulation of~\citet{baaquie2007quantum} and combining it with deep-learning surrogates and empirical market calibration.

The Propagator method, which exploits the analytical integration of the asset-price path over the log-volatility path integral, was implemented in C++ and benchmarked systematically against standard Euler--Maruyama Monte Carlo. Rather than comparing at an arbitrary path count, we determined the cost required by each method to reach the same statistical uncertainty. On this equal footing, the Propagator matched the $\mathcal{O}(10^{-4})$ uncertainty of a 50,000-path Monte Carlo baseline using only $10{,}000$ paths, yielding a $3.7\times$ to $15\times$ execution speedup and a $2\times$ reduction in memory footprint. The advantage was most pronounced for deep OTM contracts and long maturities, where the Propagator's analytical error estimate remained essentially flat while Monte Carlo uncertainty grew nearly fourfold. We also identified and diagnosed the method's main limitation: under extreme volatility-of-volatility and low-$\alpha$ regimes, heavy tails in the terminal log-price distribution cause the fixed spatial grid to leak probability mass outside its boundaries, breaking Put--Call parity and requiring variance-dependent boundary scaling. A complementary sensitivity analysis clarified the distinct and largely separable role of each model parameter on the implied volatility surface: $\sigma_0$ sets the overall level, $\rho$ governs skew, $\xi$ controls smile convexity, $\alpha$ regulates the model's responsiveness to volatility shocks, and $\lambda,\mu$ jointly set the long-term mean-reversion level $V^*$ that dominates the surface at longer horizons.

Because calibration requires thousands of forward evaluations per trading date, we trained ResNet and Mixture-of-Experts neural surrogates (PricerNet and IVNet) on Propagator-generated data. The surrogates achieved sub-percent pricing errors for $\alpha=1.0$, remained internally consistent between price- and IV-space predictions, and satisfied no-arbitrage convexity constraints almost everywhere in the test domain for $\alpha\in\{0.5,1.0\}$. Degradation was confined to a stress corner (extreme negative $\rho$, low $\lambda$ and strongly negative $\mu$) and to near-zero-$\mathrm{vega}$ regions where Black--Scholes inversion mechanically amplifies otherwise small price errors---both diagnosed explicitly rather than left as unexplained outliers. For $\alpha=0.75$ specifically, this corner is not empirically remote: roughly two in five of its SPX calibrations sit close to it, so price convexity should not be assumed for $\alpha=0.75$ calibrations under any of the four losses; the Exotics Desk penalty acts on implied-volatility curvature and was inactive in our sample.

The differentiable architecture further enabled closed-form Greeks via automatic differentiation, exploiting the degree-1 homogeneity of option prices to recover Delta and Gamma without finite differences or input perturbation. Applying the trained surrogates to sixteen trading days of SPX option chains, we compared four calibration objectives representing different market participants. The Market Maker and Exotics Desk losses produced the most balanced fits, the Exotics Desk penalty being inactive in our sample. The Structurer loss traded a small loss of overall accuracy for improved fit in the OTM call wing, whereas the Risk Manager loss, by discarding put information, systematically failed to identify the correlation and volatility-of-volatility parameters governing the left tail. These results confirm, in an empirical setting, that the choice of calibration loss must be aligned with its intended downstream use~\citep{christoffersen2004}.

Finally, identifiability of the mean-reversion parameters from a single daily cross-section proved regime-dependent rather than uniformly absent. $\mu$ converges to the edge $\mu\approx0$ (no mean reversion) for $\alpha=1.0$, is the only parameter that varies meaningfully day to day for $\alpha=0.5$ (where $\rho$ and $\xi$ instead sit pinned at their calibration bounds, a pattern more consistent with overly restrictive bounds than genuine non-identification), and shows a bimodal split for $\alpha=0.75$.

Taken together, these results show that pairing an efficient path-integral pricing engine with neural surrogates makes real-time, arbitrage-aware calibration of stochastic volatility models computationally tractable without sacrificing pricing accuracy. Natural extensions include joint calibration across multiple trading dates to better identify the mean-reversion parameters, adaptive (rather than static) spatial grids to address the Propagator's main limitation in extreme regimes, and extension of the framework to multi-asset and path-dependent payoffs, although for the latter the asset-price path can no longer, in general, be integrated out analytically.

\begin{appendices}

\section{Monte Carlo and IV Algorithms}\label{app:mc_logv}

\begin{algorithm}[H]
\caption{Standard Monte Carlo Pricer (for a European Option)}\label{alg:mc}
\begin{algorithmic}[1]
\Require Parameters $\rho, \xi, \alpha, \mu, \lambda, r$; spot $S_0$, strike $K$, maturity $T$; $N_{\mathrm{path}}$, $N_{\mathrm{steps}}$
\Ensure Option price $C$ and standard error $\sigma_C$
\State $y_0 \Leftarrow \log V_0$
\State $dt \Leftarrow T / N_{\mathrm{steps}}$
\State $\rho' \Leftarrow \sqrt{1-\rho^2}$
\State $D \Leftarrow e^{-rT}$
\For{$k = 1$ to $N_{\mathrm{path}}$}
    \State $x \Leftarrow \log S_0$
    \State $y \Leftarrow y_0$
    \For{$n = 1$ to $N_{\mathrm{steps}}$}
        \State Draw $Z_1, Z_2 \sim \mathcal{N}(0,1)$
        \State $V \Leftarrow e^{y}$
        \State $x \Leftarrow x + (r - \frac{1}{2}V)dt + \sqrt{V}(\rho Z_1 + \rho' Z_2)\sqrt{dt}$
        \State $\xi_{\mathrm{eff}} \Leftarrow \xi e^{y(\alpha-1)}$
        \State $y \Leftarrow \max(y + (\lambda e^{-y} + \mu - \frac{1}{2}\xi_{\mathrm{eff}}^2)dt + \xi_{\mathrm{eff}}\sqrt{dt}Z_1, -30.0)$
    \EndFor
    \State $P_k \Leftarrow \max(e^{x} - K, 0)$
\EndFor
\State $\overline{P} \Leftarrow \frac{1}{N_{\mathrm{path}}} \sum_{k=1}^{N_{\mathrm{path}}} P_k$
\State $s^2 \Leftarrow \left( \frac{1}{N_{\mathrm{path}}} \sum_{k=1}^{N_{\mathrm{path}}} P_k^2 \right) - \overline{P}^2$
\State $C \Leftarrow D \times \overline{P}$
\State $\sigma_C \Leftarrow D \sqrt{s^2 / N_{\mathrm{path}}}$
\end{algorithmic}
\end{algorithm}

\vspace{1cm}

\begin{algorithm}[H]
\caption{Monte Carlo Path Integral (for a European Option)~\citep{baaquie2000_simulation_sv_path_integration,baaquie2007quantum}}\label{alg:propagator}
\begin{algorithmic}[1]
\Require Parameters $\rho, \xi, \alpha, \mu, \lambda, r$; spot $S_0$, strike $K$, maturity $T$; $N_{\mathrm{path}}$, $N_{\mathrm{steps}}$, grid size $N_x$
\Ensure Option price $C$ and analytical uncertainty $\sigma_C$
\State $y_0 \Leftarrow \log V_0$
\State $dt \Leftarrow T / N_{\mathrm{steps}}$
\State $\Delta x \Leftarrow (x_{\max} - x_{\min}) / (N_x - 1)$
\State $\rho_{\mathrm{inv}} \Leftarrow \rho / \xi$
\State $\bar{\rho} \Leftarrow 1 - \rho^2$
\For{$k = 1$ to $N_{\mathrm{path}}$}
    \State $y \Leftarrow y_0$
    \State $T_1^{(k)} \Leftarrow 0$
    \State $T_2^{(k)} \Leftarrow 0$
    \For{$n = 1$ to $N_{\mathrm{steps}}$}
        \State Draw $Z \sim \mathcal{N}(0,1)$
        \State $\xi_{\mathrm{eff}} \Leftarrow \xi \exp(y(\alpha - 1))$
        \State $\mu_{\mathrm{drift}} \Leftarrow (\lambda e^{-y} + \mu - \frac{1}{2}\xi_{\mathrm{eff}}^2) \times dt$
        \State $dW \Leftarrow \xi_{\mathrm{eff}} \sqrt{dt} Z$
        \State $T_1^{(k)} \Leftarrow T_1^{(k)} + e^{y}$
        \State $T_2^{(k)} \Leftarrow T_2^{(k)} + e^{y(1.5-\alpha)} \times (dW / dt)$
        \State $y \Leftarrow \max(y + \mu_{\mathrm{drift}} - dW, -30.0)$
    \EndFor
\EndFor
\For{$k = 1$ to $N_{\mathrm{path}}$}
    \State $\mathrm{Var}_k \Leftarrow \bar{\rho} \times dt \times T_1^{(k)}$
    \State $c_k \Leftarrow rT - dt \times ( \frac{1}{2}T_1^{(k)} + \rho_{\mathrm{inv}} T_2^{(k)} )$
    \State $\mathcal{N}_k \Leftarrow (2\pi \mathrm{Var}_k)^{-1/2}$
    \State $v_k \Leftarrow 1 / (2\mathrm{Var}_k)$
\EndFor
\State $\hat{C} \Leftarrow 0$
\State $\hat{E} \Leftarrow 0$
\For{$j = 1$ to $N_x$}
    \State $x_j \Leftarrow x_{\min} + (j-1)\Delta x$
    \State $f_j \Leftarrow \max(e^{x_j} - K, 0)$
    \If{$f_j > 0$}
        \State $G_j \Leftarrow \frac{1}{N_{\mathrm{path}}} \sum_{k=1}^{N_{\mathrm{path}}} \mathcal{N}_k \exp\left( -(x_j - \log S_0 - c_k)^2 v_k \right)$
        \State $\hat{C} \Leftarrow \hat{C} + G_j \times f_j$
        \State $\hat{E} \Leftarrow \hat{E} + (G_j^2 \times f_j^2 / N_{\mathrm{path}})$
    \EndIf
\EndFor
\State $C \Leftarrow e^{-rT} \Delta x \hat{C}$
\State $\sigma_C \Leftarrow e^{-rT} \Delta x \sqrt{\hat{E}}$
\end{algorithmic}
\end{algorithm}

\end{appendices}

\section*{Declaration of Interest}
The authors report no conflicts of interest. The authors alone are responsible for the content and writing of the paper.

\subsection*{Data Availability}
The S\&P 500 (SPX) option chain data used for calibration were retrieved from the publicly accessible Yahoo Finance API~\citep{yahoo2026}. Risk-free rates were obtained from the U.S. Department of the Treasury's publicly available daily yield curve~\citep{treasury2026}. Simulated training data for the neural network surrogates were generated by the authors using the Propagator method described in Section~\ref{sec3} and are available from the corresponding author upon reasonable request.

\subsection*{Code Availability}
The code used to implement the Propagator method, train the neural network surrogates, and perform the market calibration is publicly available at \url{https://github.com/PedroJTeigao/quantum-finance-propagator}.

\subsection*{Use of Artificial Intelligence}
Claude~\citep{anthropic2025claude} was used during the preparation of this manuscript as a coding assistant --- to help write and debug parts of the numerical implementation --- and as an editing aid, to help revise and clarify the text of the manuscript and to explain the behaviour of existing code. All AI-assisted content was reviewed, verified, and edited by the authors, who take full responsibility for the content of this paper.

\bibliographystyle{apalike}
\bibliography{sn-bibliography}

\end{document}